\documentclass[aps,pra,reprint,superscriptaddress,amsmath,amssymb,floatfix]{revtex4-2}
\usepackage[T1]{fontenc}
\usepackage{graphicx,bm,amsthm,booktabs,tikz,pgfplots}
\pgfplotsset{compat=1.4}
\usepackage[colorlinks=true,linkcolor=blue,citecolor=blue,urlcolor=blue]{hyperref}
\newtheorem{theorem}{Theorem}
\newtheorem{lemma}[theorem]{Lemma}
\newtheorem{proposition}[theorem]{Proposition}
\newcommand{\Tr}{\operatorname{Tr}}
\newcommand{\id}{\operatorname{id}}
\newcommand{\ket}[1]{|#1\rangle}
\newcommand{\bra}[1]{\langle#1|}
\newcommand{\proj}[1]{\ket{#1}\bra{#1}}
\newcommand{\dn}[1]{\left\|#1\right\|_\diamond}
\newcommand{\tn}[1]{\left\|#1\right\|_1}
\newcommand{\on}[1]{\left\|#1\right\|_\infty}
\newcommand{\CC}{\mathbb C}
\newcommand{\cE}{\mathcal E}
\newcommand{\cN}{\mathcal N}
\newcommand{\cR}{\mathcal R}
\begin{document}
\title{Quantum masking channels with qubit outputs: Exact optima and sharp approximation guarantees}
\author{Chen-Ming Bai}
\email{baichm@stdu.edu.cn}
\affiliation{Department of Mathematics and Physics, Shijiazhuang Tiedao University, Shijiazhuang, 050043, China}
\author{Yu Luo}
\email{penroseluoyu@gmail.com}
\affiliation{School of Artificial Intelligence and Computer Science, Shaanxi Normal University, Xi'an, 710062, China}
\begin{abstract}
In this paper, we determine sharp limits on hiding a quantum channel label using a single bipartite isometry, with leakage measured by the largest pairwise half diamond distance between local effective channels. For two qubit shares, the minimum simultaneous distance of complementary channels from independently optimized replacer channels is exactly $\kappa\simeq0.441601753$. Consequently, the identity and a depolarizing channel of strength $s$ have optimal leakage $\kappa s$; without a reference the optimum is $s/(2\sqrt2)$. For arbitrary families with qubit outputs, the best axis-copying leakage $w$ satisfies $w/\sqrt2\le L_*^{2,2}\le w$, with the factor $\sqrt2$ sharp even for finite families. An anisotropic Pauli example exhibits a strict, analytically certified advantage of general isometries over all axis-copying encoders. We also formulate exact maskability through the dimension of the real Hermitian difference space, unifying known qubit-state geometry and channel special cases. Finite-grid certificates and stronger amplitude-damping bounds complement the sharp minimax results. No additional key or discarded encoding environment is required.
\end{abstract}
\maketitle

\section{Introduction}
\label{sec:introduction}

Quantum information can remain accessible to a joint receiver even when it is hidden from individual subsystems. Quantum masking asks when a fixed isometry can achieve this distribution of information. The no-masking theorem excludes universal bipartite masking of unknown pure states \cite{modi2018}. It complements the no-cloning, no-broadcasting, no-deleting, and no-hiding theorems, which constrain how quantum information can be copied, erased, or redistributed \cite{wootters1982,dieks1982,barnum1996,pati2000,braunstein2007}. Restricted state sets can nevertheless be masked. For qubits, maskability is characterized by planar disks in the Bloch ball \cite{liang2019,zhu2021}; related work addresses sets of nonzero measure and higher-dimensional hyperdisks \cite{liang2020,ding2020}. Multipartite encodings and $k$-uniform masking allow different access structures \cite{li2018,shi2021}.

Approximate and probabilistic state masking \cite{li2019,li2020,li2025a} and masking with randomness \cite{lie2020} allow resources beyond a single deterministic isometry, as do private quantum channels \cite{ambainis2000,boykin2003}. Masking is also related to quantum secret sharing \cite{hillery1999,cleve1999,gottesman2000,helwig2012,bai2025,yan2026}, although masking alone does not specify a complete cryptographic protocol.

Experimental and algorithmic approaches construct encoders for chosen families \cite{liu2021,zhang2021,liu2025,li2025b,li2026,chen2026}. Here we ask how close such restricted encoders can come to the resource-constrained optimum.

The protected label may identify a quantum process rather than a state. Honeycutt \textit{et al.} introduced quantum channel masking, in which a channel output is distributed so that the local effective channels are independent of the candidate label \cite{honeycutt2026}. They characterized isometrically maskable families of unitary channels and several classes of qubit channels. In particular, a qubit channel can be masked against the identity if and only if it is unital and has a pure fixed state. Their results establish exact feasibility for important families; the minimum leakage when exact masking fails remains a separate optimization problem.

Channel masking requires the same encoder to work for every input. The local outputs may retain input dependence common to all candidates, but they must suppress differences between candidate channels. A local observer may also retain a reference entangled with the input. Such assistance can improve channel discrimination \cite{sacchi2005,piani2009}, so output-state comparisons for unassisted probes need not capture the full leakage. We therefore use the diamond norm \cite{aharonov1998}. The role of access and resource restrictions is familiar from sequential and adversarial channel discrimination and from broadcast-channel simulation \cite{sugiura2024,berta2025,fang2025}. Complementarity between privacy and correctability, together with information--disturbance relations, gives a broader setting for local inaccessibility with global recovery \cite{kretschmann2008a,kretschmann2008b}.

Here we study families of channels with arbitrary finite-dimensional inputs and qubit outputs. A single bipartite isometry encodes the output, and leakage is the largest reference-assisted pairwise distinguishability available from either share in a single use. The isometry preserves the original output globally; it uses no additional random key and discards no encoding environment. We first express exact maskability as a condition on the real span of Hermitian output differences. This condition translates the known geometry of qubit-state masking into a common test for channel families and gives an explicit encoder whenever exact masking is possible.

Our principal contributions are two sharp quantitative results for two qubit shares. The two-parameter copying isometry and its complementary Bloch matrices are known from Niu and Griffiths \cite{niu1999}; the rank-two channel normal form provides an alternative derivation \cite{rsw2002}. Rather than proposing a new canonical encoder, we optimize the simultaneous reference-assisted distances to independently chosen replacer channels. The resulting exact minimax constant, $\kappa\simeq0.441601753$, determines the optimal leakage for depolarizing families. Second, axis copying achieves a uniform factor $\sqrt2$ of the unrestricted optimum, and finite preparation families prove sharpness. Directional grids certify the axis optimization, while a rotated anisotropic Pauli example rigorously separates the two encoder classes and amplitude damping admits a stronger guarantee. These results concern worst-case leakage at fixed local dimensions, not average performance of random encoders.

The remainder of the paper is structured as follows. In Section~\ref{sec:model} we define the resources and leakage measure. Section~\ref{sec:exact} gives the exact masking criterion. Sections~\ref{sec:sharp} and \ref{sec:resources} derive the sharp decoupling constant and its consequences for depolarizing families. Section~\ref{sec:width} establishes the axis-approximation guarantee, its sharpness, finite-grid certificates, and the amplitude-damping bounds. The appendices address postselection and circuit implementation, finite-matrix certificates, and higher-dimensional extensions.

\section{Preliminaries}
\label{sec:model}
\subsection{Encoding and resources}
Let $\mathcal L(Q)$ and $\mathcal D(Q)$ denote the spaces of
linear operators and density operators, respectively, on a
finite-dimensional Hilbert space $Q$. We write
$\mathcal M_d=\mathcal L(\CC^d)$ and $d_X=\dim X$.
Consider a nonempty family of completely positive
trace-preserving (CPTP) maps,
\[
\mathfrak E=
\{\cE_\lambda:\mathcal L(Q)\to\mathcal L(Q')\},
\]
where the unknown label $\lambda$ specifies the channel applied
in a single use. A fixed isometry
$M:Q'\to A\otimes B$, independent of $\lambda$, encodes the
channel output into two shares. The associated encoding channel is
\[
\mathcal M(Y)=MYM^\dagger\ \
{\rm for\ every\ }\  Y\in\mathcal L(Q').
\]
Its complementary local channels are
\begin{equation}
\cN_X=\Tr_{\bar X}\circ\mathcal M,
\label{eq:local}
\end{equation}
where $(X,\bar X)=(A,B)\ \text{or}\ (B,A)$.

For each pair of labels, define the difference map
\begin{equation}
\Delta_{\lambda\nu}=\cE_\lambda-\cE_\nu.
\label{eq:labeldifference}
\end{equation}
Since both candidate channels are trace preserving,
$\Delta_{\lambda\nu}$ is trace annihilating:
\[
\Tr[\Delta_{\lambda\nu}(H)]=0\ \ 
\text{for every }H\in\mathcal L(Q).
\]

The isometric encoding preserves the channel output for a
receiver with access to both shares. To see this explicitly,
fix any $\tau\in\mathcal D(Q')$ and define
$\mathcal D_M:\mathcal L(A\otimes B)\to\mathcal L(Q')$ by
\begin{equation}
\mathcal D_M(Y)
=M^\dagger YM+\Tr[(I-MM^\dagger)Y]\tau.
\label{eq:decoder}
\end{equation}
Both terms define completely positive maps, and their traces
sum to $\Tr Y$. Thus $\mathcal D_M$ is CPTP and satisfies
$\mathcal D_M\circ\mathcal M=\id_{\mathcal L(Q')}$.
The encoder can be implemented by adjoining a fixed pure
ancilla and applying a joint unitary, with all encoding outputs
retained in $A$ and $B$.

Global recoverability does not by itself require an
isometric encoding. For a qubit input, consider the
random-key channel~\cite{honeycutt2026}
\begin{equation}
\mathcal C(Y)
=\frac14\sum_{k=0}^3
\sigma_kY\sigma_k^\dagger\otimes\proj{k}_B,
\label{eq:key}
\end{equation}
where $\sigma_0=I_2$, $\sigma_1,\sigma_2,\sigma_3$ are the
Pauli matrices, and $\{\ket{k}_B\}_{k=0}^3$ is an orthonormal
basis of a four-dimensional key register. The two marginal
channels are
\[
\Tr_B[\mathcal C(Y)]=\Tr(Y)\frac{I_2}{2},
\qquad
\Tr_A[\mathcal C(Y)]=\Tr(Y)\frac{I_4}{4}.
\]
A joint receiver can recover the input by reading the key $k$
and applying the inverse Pauli operation to $A$. The marginal
identities also hold after tensoring with an arbitrary reference
identity map; hence neither share, even when measured jointly
with the reference, reveals the candidate-channel label.
Nevertheless, $\mathcal C$ maps pure states to mixed states
and therefore cannot be represented by a single isometry.

Thus the lower bounds below apply to the stated isometric resources, not arbitrary recoverable randomized encodings. Appendix~\ref{app:postselection} treats fair single-Kraus postselection.

\subsection{Reference-assisted discrimination and leakage}
\label{sec:leakage}
For a fixed encoding and candidate pair, an observer must
distinguish the two effective channels on a single share. The observer
may prepare an input entangled with a reference and
measure that reference jointly with the chosen share. The probe may depend on the candidate pair under
consideration, but not on the unknown label. The observer
has no access to the environment of the original candidate
channel.

The diamond norm accounts for optimization over both the input
and the retained reference. For a linear map
$\Phi:\mathcal M_m\to\mathcal M_n$, it is defined as
\begin{equation}
\dn{\Phi}
=
\sup_{k\ge1}
\sup_{\substack{Y\in\mathcal M_k\otimes\mathcal M_m\\Y\ne0}}
\frac{\tn{(\id_k\otimes\Phi)(Y)}}{\tn{Y}},
\label{eq:diamond}
\end{equation}
where $\|\cdot\|_1$ denotes the trace norm.

By stabilization, it suffices to take
$k=m$. For Hermiticity-preserving maps, the optimum
is attained on a pure state of the input and reference
systems~\cite{Watrous2018}.

For binary discrimination between channels $\Phi_0$ and
$\Phi_1$ with equal prior probabilities, applying the
Helstrom formula to their outputs and optimizing over
reference-assisted probes yields
\begin{equation}
p_{\mathrm{succ}}
=
\frac12+\frac14\dn{\Phi_0-\Phi_1}.
\label{eq:helstrom}
\end{equation}
The half diamond distance therefore equals
$2p_{\mathrm{succ}}-1$, twice the increase in success
probability over random guessing.

We therefore define the worst-case pairwise leakage as
\begin{equation}
L(M;\mathfrak E)
=
\max_{X\in\{A,B\}}
\sup_{\lambda,\nu}
\frac12\dn{\cN_X\circ\Delta_{\lambda\nu}}.
\label{eq:leak}
\end{equation}
The maximum selects the more informative share and the supremum the most distinguishable pair (a maximum for finite families). Including $\lambda=\nu$ makes singleton leakage zero.

By Eq.~\eqref{eq:helstrom}, the corresponding worst-case
binary discrimination success probability is
\begin{equation}
p_{\mathrm{succ}}^{\mathrm{worst}}
=
\frac{1+L(M;\mathfrak E)}{2},
\label{eq:worst-success}
\end{equation}
where the worst case is understood as a supremum when
necessary. Exact masking means $L(M;\mathfrak E)=0$,
which is equivalent to
\begin{equation}
\cN_X\circ\cE_\lambda
=
\cN_X\circ\cE_\nu
\ \
\text{for all }X\in\{A,B\},\lambda,\nu.
\label{eq:exact-masking}
\end{equation}
Thus the leakage measures single-use pairwise
distinguishability. It does not, by itself, quantify
multilabel mutual-information leakage or establish
composable security for adaptive protocols.

For prescribed share dimensions $d_A$ and $d_B$, define
the optimal leakage by
\begin{equation}
L_*^{d_A,d_B}(\mathfrak E)
=
\inf_{\substack{M:Q'\to A\otimes B\\M^\dagger M=I_{Q'}}}
L(M;\mathfrak E).
\label{eq:opt}
\end{equation}
If $d_A d_B<\dim Q'$, the admissible set is empty, and
we define the infimum to be $+\infty$. Otherwise, the infimum is attained. Indeed,
the admissible isometries form a compact set. For two
encoders $M$ and $M'$, their associated encoding channels
satisfy
\[
\dn{\mathcal M-\mathcal M'}
\le 2\|M-M'\|_\infty,
\]
where $\|\cdot\|_\infty$ denotes the operator norm.

Combining this estimate with
$\dn{\Delta_{\lambda\nu}}\le2$, submultiplicativity of
the diamond norm, and contraction under partial trace
gives
\begin{equation}
\bigl|L(M;\mathfrak E)-L(M';\mathfrak E)\bigr|
\le 2\|M-M'\|_\infty.
\label{eq:encoder-continuity}
\end{equation}
The uniform bound ensures continuity even for infinite families, so compactness guarantees attainment.

For later use, we introduce the normalized Choi state
of the encoding channel. Let $d=\dim Q'$ and let $R$
be a $d$-dimensional reference system. Define
\begin{align}
\ket{\Omega_d}
&=
\frac1{\sqrt d}
\sum_{i=0}^{d-1}\ket{i}_R\ket{i}_{Q'},
\nonumber\\
\rho_{RAB}
&=
(I_R\otimes M)\proj{\Omega_d}(I_R\otimes M)^\dagger.
\label{eq:choi}
\end{align}
Since $M$ is an isometry, $\rho_{RAB}$ is pure.
Subscripts on reduced states indicate the retained
systems; for example, $\rho_{RA}=\Tr_B(\rho_{RAB})$.
In this construction, the reference is entangled with
the encoding input $Q'$, whereas the discrimination
probes considered above are prepared on the original
channel input $Q$ and a reference system.

\subsection{Bloch representation and replacer channels}
\label{sec:model-bloch}

For the qubit analysis, let $\sigma_0=I_2$ and
$\vec{\sigma}=(\sigma_1,\sigma_2,\sigma_3)^{\mathsf T}
=(X,Y,Z)^{\mathsf T}$.
Every operator $H\in\mathcal M_2$ admits the expansion
\begin{equation}
H =\frac12\left(h_0I+\vec h\cdot\vec{\sigma}\right),
\label{eq:pauli-coordinates}
\end{equation}
where $h_0=\Tr (H)$, $\vec h=(h_1,h_2,h_3)^{\mathsf T}$ and $h_a=\Tr(\sigma_aH),\ a=1,2,3$. The superscripts $\mathsf T$ and $\dagger$ denote transposition and the adjoint, respectively, and
$\vec h\cdot\vec{\sigma}=\sum_{a=1}^3h_a\sigma_a$.
The coordinates of a Hermitian operator are real,
whereas those of a general operator may be complex.

In particular, qubit states are parametrized by Bloch vectors:
\begin{equation}
\rho(\vec r)=\frac12\left(I+\vec r\cdot\vec{\sigma}\right),
\label{eq:bloch-state}
\end{equation}
where $\vec r=(r_x,r_y,r_z)^{\mathsf T}\in\mathbb R^3$ and $\|\vec r\|_2\le1$. We use $\|\cdot\|_2$ for the Hilbert--Schmidt norm of an operator
and the Euclidean norm of a vector.

A qubit channel $\Phi:\mathcal M_2\to\mathcal M_2$
is represented by a real matrix $T\in\mathbb R^{3\times3}$
and a translation vector $\vec t\in\mathbb R^3$, defined by
\begin{equation}
\begin{aligned}
\Phi(\sigma_a)&=\sum_{b=1}^3T_{ba}\sigma_b,\\
\Phi(I)&=I+\vec t\cdot\vec{\sigma}.
\end{aligned}
\label{eq:bloch-channel}
\end{equation}
Its action on states is therefore the affine transformation
\begin{equation}
\Phi(\rho(\vec r))=\rho(T\vec r+\vec t).
\label{eq:bloch-affine}
\end{equation}
For a unit measurement direction $\vec n$, this convention gives
\begin{equation}
\Tr[(\vec n\cdot\vec{\sigma})\Phi(\rho(\vec r))]
=\vec n^{\mathsf T}(T\vec r+\vec t)
=(T^{\mathsf T}\vec n)\cdot\vec r
  +\vec n\cdot\vec t.
\label{eq:measurement-direction}
\end{equation}
Thus $T^{\mathsf T}\vec n$ determines the input-dependent
part of the measurement expectation.

When the candidate channels have both qubit input and
qubit output, write $j=(\lambda,\nu)$ for a label pair
and set $\Delta_j=\Delta_{\lambda\nu}$. Define
\begin{equation}
S_j=T_\lambda-T_\nu,
\quad
\vec b_j=\vec t_\lambda-\vec t_\nu.
\label{eq:bloch-difference}
\end{equation}
Using Eq.~\eqref{eq:pauli-coordinates}, the difference map
acts on an arbitrary operator as
\begin{equation}
\Delta_j(H)
=
\frac12\left(S_j\vec h+h_0\vec b_j\right)
\cdot\vec{\sigma}.
\label{eq:affine}
\end{equation}
The identity component cancels because both candidate
channels are trace preserving, leaving a traceless output.

We also use the replacer channel
\begin{equation}
\cR_\sigma(H)=\Tr(H)\sigma,
\label{eq:replacer}
\end{equation}
where $\sigma$ is a fixed density operator on the output
space. This definition applies to arbitrary finite input
and output dimensions. For qubit operators, define the
projection onto the traceless subspace by
\begin{equation}
P_0=\id-\cR_{I_2/2},
\quad
P_0(H)=H-\frac{\Tr (H)}{2}I_2.
\label{eq:traceless-projection}
\end{equation}
Accordingly, $\cN_X\circ P_0$ extracts the traceless
component of the encoding input before applying the
local channel $\cN_X$. Unless otherwise specified,
the dimension of an identity operator is determined
by its underlying space.

Exact masking requires each local channel to annihilate
every label difference. By linearity, this condition
depends only on the space spanned by the ranges of
the difference maps, which we characterize next.

\section{Exact classification for qubit outputs}
\label{sec:exact}

For channels with arbitrary finite-dimensional inputs and
qubit outputs, exact maskability depends only on the real
span of Hermitian output differences:
\begin{equation}
\begin{aligned}
W(\mathfrak E)
=\operatorname{span}_{\mathbb R}
\bigl\{
&\Delta_{\lambda\nu}(H):
H\in\mathcal L(Q),\\
&H=H^\dagger,\ \lambda,\nu
\bigr\}
\subseteq\mathsf H_0(2),
\end{aligned}
\label{eq:W}
\end{equation}
where $\mathsf H_0(2)$ is the three-dimensional real
space of traceless Hermitian qubit operators, equipped
with the inner product $\langle G,H\rangle=\Tr(GH)$.
The inclusion follows because each difference map is
Hermiticity preserving and trace annihilating.
We write $W=W(\mathfrak E)$ when the family is clear
from context.

This difference-space formulation unifies the planar qubit-state masking geometry \cite{liang2019,zhu2021} with the qubit-channel special cases of Honeycutt \textit{et al.}~\cite{honeycutt2026}. Complementary Choi purities give necessity; an axis orthogonal to the difference space gives sufficiency.

\begin{theorem}[Difference-space criterion]
\label{thm:exact}
A channel family with arbitrary finite-dimensional input
and qubit output admits exact bipartite isometric masking
with finite-dimensional shares if and only if
\[
\dim_{\mathbb R}W(\mathfrak E)\le2.
\]
Equivalently, there exists a unit vector
$\vec n\in\mathbb R^3$ such that
\begin{equation}
\Delta_{\lambda\nu}^\dagger
(\vec n\cdot\vec{\sigma})=0
\ \ 
\text{for all }\lambda,\nu.
\label{eq:normal}
\end{equation}
Whenever exact masking is possible, an axis-copying
isometry into two qubit shares suffices.
\end{theorem}

\begin{proof}
\emph{Necessity.}
Suppose that an isometry $M:Q'\to A\otimes B$
exactly masks the family, with $A$ and $B$ finite
dimensional. Since $W\subseteq\mathsf H_0(2)$,
it suffices to exclude $W=\mathsf H_0(2)$.
Exact masking requires
\[
\cN_X\circ\Delta_{\lambda\nu}=0
\qquad
\text{for all }X\in\{A,B\},\lambda,\nu.
\]
If $W=\mathsf H_0(2)$, each local channel therefore
vanishes on every traceless Hermitian operator.
By complex linearity, it also vanishes on every
traceless operator.

For an arbitrary $Y\in\mathcal M_2$, the decomposition
\[
Y=\frac{\Tr (Y)}{2}I_2+P_0(Y)
\]
then gives
\begin{equation}
\cN_X(Y)=\Tr(Y)\sigma_X,
\qquad
\sigma_X=\cN_X(I_2/2).
\label{eq:local-replacer}
\end{equation}
Thus both complementary local channels would have
to be replacer channels.

To rule out this possibility, consider the pure
normalized Choi state $\rho_{RAB}$ defined in
Eq.~\eqref{eq:choi}, with $d=2$.
Eq.~\eqref{eq:local-replacer} implies
\[
\rho_{RA}=\frac{I_R}{2}\otimes\sigma_A,
\qquad
\rho_B=\sigma_B.
\]
Since $\rho_{RAB}$ is pure, the reduced states across
the bipartition $RA|B$ have the same nonzero eigenvalues.
Consequently,
\begin{equation}
\begin{aligned}
\Tr(\sigma_B^2)
&=\Tr(\rho_{RA}^2)\\
&=\Tr[(I_R/2)^2]\Tr(\sigma_A^2)
=\frac12\Tr(\sigma_A^2).
\end{aligned}
\label{eq:purity-A}
\end{equation}
Exchanging $A$ and $B$ similarly yields
\begin{equation}
\Tr(\sigma_A^2)=\frac12\Tr(\sigma_B^2).
\label{eq:purity-B}
\end{equation}
Together, these identities force both purities to
vanish. This contradicts
\[
\Tr(\sigma_X^2)\ge\frac1{d_X}>0
\]
for finite-dimensional density operators.
Hence $W\ne\mathsf H_0(2)$, establishing
$\dim_{\mathbb R}W\le2$.

\emph{Sufficiency.}
Suppose that $\dim_{\mathbb R}W\le2$.
There is then a nonzero traceless Hermitian operator
orthogonal to $W$. Rescaling its Pauli-coordinate
vector, we may write this operator as
$\vec n\cdot\vec{\sigma}$ with $\|\vec n\|_2=1$.
For every label pair, Hilbert--Schmidt duality gives
\begin{equation}
\begin{aligned}
&\Tr[(\vec n\cdot\vec{\sigma})
       \Delta_{\lambda\nu}(H)]=0
\quad\text{for all }H=H^\dagger\\
&\hspace{2em}\Longleftrightarrow\quad
\Delta_{\lambda\nu}^\dagger
(\vec n\cdot\vec{\sigma})=0.
\end{aligned}
\label{eq:orthogonality}
\end{equation}
Conversely, a unit vector satisfying
Eq.~\eqref{eq:normal} defines a nonzero normal to $W$,
so that condition is equivalent to
$\dim_{\mathbb R}W\le2$.

Let $\ket{\vec n,\pm}$ denote normalized eigenstates
of $\vec n\cdot\vec{\sigma}$ with eigenvalues $\pm1$.
Define
\begin{equation}
M_{\vec n}\ket{\vec n,+}=\ket{00},
\qquad
M_{\vec n}\ket{\vec n,-}=\ket{11}.
\label{eq:copy}
\end{equation}
This map sends an orthonormal basis to orthonormal
vectors and is therefore an isometry.
The encoding is symmetric under exchange of the
two shares, so both local channels are identical.
Denoting either local channel by $\cN_{\vec n}$,
we obtain
\begin{equation}
\begin{aligned}
\cN_{\vec n}(Y)
={}&\bra{\vec n,+}Y\ket{\vec n,+}\proj0+\bra{\vec n,-}Y\ket{\vec n,-}\proj1\\
={}&\Tr(Y)\frac{I_2}{2}
+\frac12\Tr[(\vec n\cdot\vec{\sigma})Y]Z,
\end{aligned}
\label{eq:axis}
\end{equation}
where $Z=\sigma_3$ acts on the output share.
The second equality follows from the spectral
projectors
\[
\proj{\vec n,\pm}
=\frac12(I_2\pm\vec n\cdot\vec{\sigma}),
\]
which imply
\[
\bra{\vec n,\pm}Y\ket{\vec n,\pm}
=
\frac12\left(
\Tr (Y)\pm\Tr[(\vec n\cdot\vec{\sigma})Y]
\right).
\]

Now substitute $Y=\Delta_{\lambda\nu}(H)$ into
Eq.~\eqref{eq:axis}, initially for Hermitian $H$.
The first term vanishes because
$\Delta_{\lambda\nu}$ is trace annihilating,
and the second vanishes by
Eq.~\eqref{eq:orthogonality}. Thus
\[
\cN_{\vec n}(\Delta_{\lambda\nu}(H))=0.
\]
Complex linearity extends this equality to every
$H\in\mathcal L(Q)$, establishing the map identity
$\cN_{\vec n}\circ\Delta_{\lambda\nu}=0$.
It remains valid after tensoring with the identity
map on any reference system.
Therefore $M_{\vec n}$ exactly masks the family,
using only two qubit shares.
\end{proof}

The criterion has three useful consequences: it connects
channel masking to state-masking geometry, recovers the
known identity-pair criterion, and gives a finite-matrix
test. A nonunital example then shows how local outputs can
retain input dependence while hiding the channel label.

\textit{Relation to state masking.} The difference-space criterion can also be understood
through the geometry of maskable qubit states.
Let $H_1,\ldots,H_k$ be a real basis of $W$, and choose
$t>0$ sufficiently small that
\begin{equation}
\rho_0=\frac{I_2}{2},
\qquad
\rho_i=\frac{I_2}{2}+tH_i,
\quad i=1,\ldots,k,
\label{eq:auxiliary-states}
\end{equation}
are density operators. Such a choice exists because
$I_2/2$ is strictly positive and each $H_i$ is Hermitian
and traceless. If $k=0$, the auxiliary set consists
only of $\rho_0$.

For any fixed encoding and either share,
\[
\cN_X(\rho_i)-\cN_X(\rho_0)=t\,\cN_X(H_i).
\]
Thus both local channels annihilate $W$ if and only if
they map all auxiliary states to the same respective
local outputs. Exact masking of the channel family
is therefore equivalent to exact masking of this
auxiliary state set.

The Bloch vectors of the auxiliary states have affine
span of dimension $k$. They lie in a common planar
disk of the Bloch ball if and only if $k\le2$.
The disk characterization of maskable qubit
states~\cite{zhu2021} therefore recovers
Theorem~\ref{thm:exact}. The auxiliary states encode
the structure of $W$ and need not be actual outputs
of the candidate channels. In particular, the
criterion does not require candidate outputs
obtained from different inputs to lie in a single
disk. The direct proof makes the common normal direction and
the corresponding masking isometry explicit.

\textit{A channel paired with the identity.} 
For the binary qubit family $\{\id,\cE\}$,
Eq.~\eqref{eq:normal} reduces to
\begin{equation}
\cE^\dagger(\vec n\cdot\vec{\sigma})
=\vec n\cdot\vec{\sigma}.
\label{eq:identity-fixed-observable}
\end{equation}
Taking expectations in the two eigenstates
$\ket{\vec n,\pm}$ gives
\begin{equation}
\Tr\!\left[
(\vec n\cdot\vec{\sigma})
\cE(\proj{\vec n,\pm})
\right]=\pm1.
\label{eq:extremal-expectations}
\end{equation}
A state attaining either extremal eigenvalue must
be supported on the corresponding one-dimensional
eigenspace. Hence
\[
\cE(\proj{\vec n,\pm})=\proj{\vec n,\pm}.
\]
Adding these identities yields $\cE(I_2)=I_2$.
Thus $\cE$ is unital and has a pure fixed state.

Conversely, suppose that $\cE$ is unital and fixes
a pure state $\proj{\vec n,+}$. Since
$\proj{\vec n,-}=I_2-\proj{\vec n,+}$,
it also fixes the orthogonal pure state
$\proj{\vec n,-}$. For any Kraus representation
$\cE(H)=\sum_\ell K_\ell H K_\ell^\dagger$,
the rank-one identities
\[
\sum_\ell
K_\ell\proj{\vec n,\pm}K_\ell^\dagger
=\proj{\vec n,\pm}
\]
imply that every $K_\ell$ maps each eigenvector
into its own one-dimensional span. Each Kraus
operator is therefore diagonal in this basis
and commutes with $\vec n\cdot\vec{\sigma}$.
Using trace preservation, we obtain
\begin{align}
\cE^\dagger(\vec n\cdot\vec{\sigma})
&=\sum_\ell
K_\ell^\dagger(\vec n\cdot\vec{\sigma})K_\ell
\nonumber\\
&=(\vec n\cdot\vec{\sigma})
\sum_\ell K_\ell^\dagger K_\ell
=\vec n\cdot\vec{\sigma}.
\end{align}
Consequently, for $\{\id,\cE\}$, the difference-space
criterion is equivalent to requiring $\cE$ to be
unital with a pure fixed state. This recovers the
criterion of Ref.~\cite{honeycutt2026} as a special
case of Theorem~\ref{thm:exact}.

\textit{A finite-matrix criterion.} For a finite family with qubit input and output,
the difference-space criterion becomes a rank test.
Let $j$ enumerate the $m=N(N-1)/2$ unordered pairs
of $N\ge2$ candidate labels. Using the Bloch
parameters in Eq.~\eqref{eq:affine}, define
\begin{equation}
\begin{aligned}
C_j&=[\,\vec b_j\mid S_j\,]\in\mathbb R^{3\times4},\\
C&=[\,C_1\ \cdots\ C_m\,]\in\mathbb R^{3\times4m}.
\end{aligned}
\label{eq:C}
\end{equation}
The Pauli-coordinate vector of $\Delta_j(H)$ is
\[
C_j
\begin{pmatrix}
h_0\\
\vec h
\end{pmatrix}.
\]
Every real choice of $(h_0,\vec h)$ corresponds
to a Hermitian input operator. The column space
of $C$ therefore represents $W$ in Pauli coordinates,
and
\begin{equation}
\dim_{\mathbb R}W=\operatorname{rank}C.
\label{eq:rank-W}
\end{equation}
Exact masking is thus equivalent to
$\ker C^{\mathsf T}\ne\{0\}$.
Any unit vector in this kernel specifies an
axis-copying encoder through Eq.~\eqref{eq:copy}.

For exact feasibility, the matrix can be reduced
by fixing a reference label $\lambda_0$ and retaining
only the $N-1$ differences
$\cE_\lambda-\cE_{\lambda_0}$.
Let $\widetilde C\in\mathbb R^{3\times4(N-1)}$
be the resulting block matrix. Since
\begin{equation}
\cE_\lambda-\cE_\nu
=(\cE_\lambda-\cE_{\lambda_0})-(\cE_\nu-\cE_{\lambda_0}),
\label{eq:reference-differences}
\end{equation}
$C$ and $\widetilde C$ have the same column space.
Thus they have the same rank, with
\[
\ker C^{\mathsf T}=\ker\widetilde C^{\mathsf T}.
\]
Computing the rank and transpose kernel of
$\widetilde C$ therefore suffices to decide exact
maskability and construct a masking axis.
This reduction preserves the difference space,
but not necessarily the largest pairwise distance.
The quantitative certificates in
Appendix~\ref{app:certificate} accordingly use
the full matrix $C$ containing all label pairs.

\textit{A nonunital example without an identity candidate.} 
The criterion also applies when neither candidate
is the identity or even unital. Consider two
measure-and-prepare channels $\cE_0$ and $\cE_1$.
Each measures $Z$ and, conditional on the outcome
$\pm$, prepares a state with Bloch vector
$\vec v_\pm^{(\ell)}$, where $\ell=0,1$.
Explicitly,
\begin{equation}
\cE_\ell(\rho(\vec r))
=\frac{1+r_z}{2}\rho(\vec v_+^{(\ell)})+\frac{1-r_z}{2}\rho(\vec v_-^{(\ell)}).
\label{eq:measure-prepare-example}
\end{equation}
Choose
\begin{equation}
\begin{aligned}
\vec v_+^{(0)}&=(1/2,0,1/2)^{\mathsf T},&
\vec v_-^{(0)}&=(0,0,-1/2)^{\mathsf T},\\
\vec v_+^{(1)}&=(1/2,1/2,0)^{\mathsf T},&
\vec v_-^{(1)}&=(0,1/4,-1/4)^{\mathsf T}.
\end{aligned}
\label{eq:preparation-vectors}
\end{equation}
All four vectors lie in the Bloch ball, so the
construction defines valid CPTP maps.
Their translation vectors are
\begin{equation}
\vec t_0=(1/4,0,0)^{\mathsf T},
\qquad
\vec t_1=(1/4,3/8,-1/8)^{\mathsf T},
\end{equation}
and both channels are therefore nonunital.

Comparing the prepared states for the same
measurement outcome gives
\begin{align}
\vec v_+^{(0)}-\vec v_+^{(1)}
&=(0,-1/2,1/2)^{\mathsf T},
\nonumber\\
\vec v_-^{(0)}-\vec v_-^{(1)}
&=(0,-1/4,-1/4)^{\mathsf T}.
\label{eq:preparation-differences}
\end{align}
These vectors are linearly independent and span
the $yz$ plane. They are realized by the two
$Z$-eigenstate inputs, and every other output
difference is a linear combination of them.
Hence
\[
W=\operatorname{span}_{\mathbb R}\{Y,Z\}.
\]
The common normal is
$\vec n=\vec e_x=(1,0,0)^{\mathsf T}$, so copying
the $X$ eigenbasis exactly masks the pair.

At the same time, both candidate outputs have
the same input-dependent $x$ coordinate,
\[
[\vec r_{\mathrm{out}}^{(0)}]_x
=
[\vec r_{\mathrm{out}}^{(1)}]_x
=
\frac{1+r_z}{4}.
\]
Eq.~\eqref{eq:axis} therefore gives, for either
candidate and either share,
\begin{equation}
(\cN_{\vec e_x}\circ\cE_\ell)(\rho(\vec r))
=
\frac{I_2}{2}+\frac{1+r_z}{8}Z,
\qquad \ell=0,1.
\label{eq:shared-input-dependence}
\end{equation}
The local output depends on the input through $r_z$
but is independent of the channel label.
Exact channel masking therefore need not erase input
information shared by the candidates.
\section{Sharp simultaneous decoupling for two qubit shares}
\label{sec:sharp}

When exact masking fails, a useful benchmark is the
smallest simultaneous distance of the two complementary
local channels from replacer channels. In this section,
the encoding input $Q'$ and both shares are qubits.
The original channel input $Q$ need not be a qubit.

An exact norm formula and an optimal-center lemma reduce
the problem to the linear Bloch matrices. The normal form
for complementary qubit channels then leaves a
two-parameter minimax problem, which we solve on a
circular arc. The resulting bound determines the optimal
label leakage for depolarizing families.

\subsection{Centered diamond norm and optimal replacer channel}
\label{sec:centered-norm}

For a qubit channel $\cN$, the centered map
$\cN\circ P_0$ is Hermiticity preserving, trace
annihilating, and vanishes on the identity. It is therefore determined by the linear Bloch matrix.
Its diamond norm has the following singular-value formula, obtained by the Pauli-channel Bell-probe argument of Sacchi \cite{sacchi2005}, expressed here for a centered Hermiticity-preserving map.

\begin{lemma}[Diamond norm of a centered qubit map]
\label{lem:norm}
Let $\Phi:\mathcal M_2\to\mathcal M_2$ be a complex-linear,
Hermiticity-preserving, trace-annihilating map satisfying
$\Phi(I_2)=0$. Define its real Pauli matrix $T$ by
\[
\Phi(\sigma_a)=\sum_{b=1}^3T_{ba}\sigma_b.
\]
If the singular values of $T$ are
$s_1\ge s_2\ge s_3\ge0$, then
\begin{equation}
\frac12\dn{\Phi}
=
\max\left\{
\frac{s_1}{2},
\frac{s_1+s_2+s_3}{4}
\right\}.
\label{eq:norm}
\end{equation}
\end{lemma}

\begin{proof}
Hermiticity preservation makes $T$ real. By absorbing
reflections in its singular-value decomposition into
the diagonal entries, we may write
\[
T=R_{\mathrm{out}}
\operatorname{diag}(\lambda_1,\lambda_2,\lambda_3)
R_{\mathrm{in}}^{\mathsf T},
\]
where $R_{\mathrm{out}},R_{\mathrm{in}}\in SO(3)$ and
$|\lambda_a|=s_a$. Proper rotations of the Bloch sphere
are induced by unitary conjugations. Since the diamond
norm is invariant under input and output unitary
conjugations, it suffices to consider
\[
\Phi(\sigma_a)=\lambda_a\sigma_a,
\qquad a=1,2,3.
\]

Let $\mathcal U_k(H)=\sigma_kH\sigma_k$ for
$k=0,1,2,3$, with $\sigma_0=I_2$.
The diagonal map can be written as
\[
\Phi=\sum_{k=0}^3c_k\mathcal U_k.
\]
The condition $\Phi(I_2)=0$ gives $\sum_kc_k=0$,
while comparison of the coefficients of each
$\sigma_a$ gives
\[
c_0+c_a-
\sum_{\substack{k=1\\k\ne a}}^3c_k
=\lambda_a.
\]
Solving these equations yields
\begin{equation}
\begin{aligned}
4c_0&=\lambda_1+\lambda_2+\lambda_3,\\
4c_1&=\lambda_1-\lambda_2-\lambda_3,\\
4c_2&=-\lambda_1+\lambda_2-\lambda_3,\\
4c_3&=-\lambda_1-\lambda_2+\lambda_3.
\end{aligned}
\label{eq:coefficients}
\end{equation}
Since each $\mathcal U_k$ is a unitary channel,
$\dn{\mathcal U_k}=1$, and the triangle inequality gives
\[
\dn{\Phi}\le\sum_{k=0}^3|c_k|.
\]

To show that this bound is attained, apply
$\id_2\otimes\Phi$ to the normalized maximally entangled
state $\proj{\Omega_2}$ defined in Eq.~\eqref{eq:choi}.
The vectors
\[
\ket{B_k}=(I_2\otimes\sigma_k)\ket{\Omega_2}
\]
form an orthonormal Bell basis because
$\Tr(\sigma_j^\dagger\sigma_k)/2=\delta_{jk}$.
Consequently,
\begin{equation}
(\id_2\otimes\Phi)(\proj{\Omega_2})
=
\sum_{k=0}^3c_k\proj{B_k},
\label{eq:bell-output}
\end{equation}
whose trace norm is $\sum_k|c_k|$. Hence
\begin{equation}
\dn{\Phi}=\sum_{k=0}^3|c_k|.
\label{eq:pauli-norm}
\end{equation}

Output Pauli conjugations reverse any pair of signs of the $\lambda_a$ and permute the $c_k$. Combining these conjugations with an overall sign change removes all negative signs while preserving $\sum_k|c_k|$. Thus the norm depends only on the singular values.

Evaluating Eq.~\eqref{eq:coefficients} with
$\lambda_a=s_a$ therefore gives
\[
4\sum_{k=0}^3|c_k|
=
3s_1+s_2+s_3+|s_1-s_2-s_3|.
\]
If $s_1\ge s_2+s_3$, the right-hand side equals
$4s_1$; otherwise, it equals
$2(s_1+s_2+s_3)$.
Together with Eq.~\eqref{eq:pauli-norm}, these
two cases establish Eq.~\eqref{eq:norm}.
\end{proof}

A maximally entangled probe attains the diamond norm
in both branches of Eq.~\eqref{eq:norm}.
By contrast, a pure qubit probe whose Bloch vector
lies along a right singular direction associated
with $s_1$ attains half trace norm $s_1/2$.
Thus an unassisted probe is also optimal when
$s_1\ge s_2+s_3$, whereas reference assistance
gives a strict improvement when $s_1<s_2+s_3$.

The trace-annihilating assumption is essential.
For example, the map
\[
\Psi(H)=\Tr(ZH)\frac{I_2}{2}
\]
satisfies $\Psi(I_2)=0$ and has a vanishing
Pauli-to-Pauli block, but $\Psi(Z)=I_2$.
For an arbitrary operator $S$ on a reference
system and the input qubit,
\[
(\id_R\otimes\Psi)(S)
=
\Tr_Q[(I_R\otimes Z)S]\otimes\frac{I_2}{2}.
\]
Trace-norm duality bounds the norm of this output
by $\tn{S}$, while the input $\proj0$ attains
output trace norm one. Hence $\dn{\Psi}=1$,
which cannot be inferred from its Pauli-to-Pauli
block alone.

The output of the maximally mixed input is an optimal
replacer center for every qubit channel.

\begin{lemma}[Optimal replacer center]
\label{lem:center}
For any qubit channel
$\cN:\mathcal M_2\to\mathcal M_2$ and any
$\sigma\in\mathcal D(\CC^2)$,
\begin{equation}
\dn{\cN-\cR_\sigma}
\ge
\dn{\cN\circ P_0}.
\label{eq:center-bound}
\end{equation}
Equality is attained at $\sigma_*=\cN(I_2/2)$.
In particular,
\begin{equation}
\inf_{\sigma\in\mathcal D(\CC^2)}
\dn{\cN-\cR_\sigma}
=
\dn{\cN\circ P_0}.
\label{eq:center}
\end{equation}
\end{lemma}

\begin{proof}
As in the proof of Lemma~\ref{lem:norm}, input
and output unitary conjugations bring the linear
Bloch matrix of $\cN$ to a real diagonal form.
The replacer center is transformed by the same
output conjugation. These changes preserve the
diamond norm. Moreover, input unitary conjugations
commute with $P_0$, so it suffices to prove the
claim in this diagonal representation.

Set $\Phi=\cN-\cR_\sigma$. Then
$\Phi(\sigma_a)=\lambda_a\sigma_a$, while
$\Phi(I_2)$ is traceless and Hermitian.
Consider the Pauli average
\begin{equation}
\mathcal T(\Phi)
=
\frac14\sum_{k=0}^3
\mathcal U_k\circ\Phi\circ\mathcal U_k.
\label{eq:pauli-average}
\end{equation}
On each $\sigma_a$, the input and output
conjugations contribute the same sign, so every
term gives $\lambda_a\sigma_a$.
On $I_2$, the input conjugation has no effect,
and averaging the output conjugations removes
every Pauli component of $\Phi(I_2)$.
Thus $\mathcal T(\Phi)$ agrees with $\cN$ on
the traceless subspace and vanishes on $I_2$:
\[
\mathcal T(\Phi)=\cN\circ P_0.
\]
Convexity and unitary invariance of the diamond
norm imply
\begin{align}
\dn{\cN\circ P_0}
&\le
\frac14\sum_{k=0}^3
\dn{\mathcal U_k\circ\Phi\circ\mathcal U_k}
\nonumber\\
&=\dn{\Phi}
=\dn{\cN-\cR_\sigma}.
\end{align}

Finally, choosing $\sigma_*=\cN(I_2/2)$ gives
\[
\cR_{\sigma_*}=\cN\circ\cR_{I_2/2},
\]
and hence
\[
\cN-\cR_{\sigma_*}=\cN\circ P_0.
\]
This attains the lower bound and proves
Eq.~\eqref{eq:center}.
\end{proof}

The optimal center $\cN(I_2/2)$ need not be unique.
The proof uses the Pauli structure, and we invoke this
optimality only for channels with qubit input and output.

\textit{Relation to approximate state-masking measures.} 
To distinguish pairwise output variation from
distance to a fixed center, define
\begin{align}
d_{\mathrm{pair}}(\cN)
&=
\sup_{\rho,\tau\in\mathcal D(\CC^2)}
\frac12\tn{\cN(\rho)-\cN(\tau)},
\nonumber\\
d_{\mathrm{cen}}^{\mathrm{nr}}(\cN)
&=
\sup_{\rho\in\mathcal D(\CC^2)}
\frac12\tn{\cN(\rho)-\cN(I_2/2)},
\nonumber\\
d_{\mathrm{cen}}^{\mathrm{ea}}(\cN)
&=
\frac12\dn{\cN-\cR_{\cN(I_2/2)}}.
\label{eq:metric-comparison}
\end{align}
Here $\mathrm{nr}$ denotes the absence of a
reference, and $\mathrm{ea}$ denotes
entanglement-assisted discrimination.

Let $T$ be the linear Bloch matrix of $\cN$.
For states with Bloch vectors $\vec r$ and
$\vec s$,
\[
\frac12\tn{\cN(\rho(\vec r))-\cN(\rho(\vec s))}
=
\frac12\|T(\vec r-\vec s)\|_2.
\]
The largest separation in the Bloch ball is
attained by antipodal unit vectors. Maximizing
along a largest right singular direction of
$T$ therefore gives
\begin{equation}
\begin{aligned}
d_{\mathrm{pair}}(\cN)
&=\|T\|_{2\to2},\\
d_{\mathrm{cen}}^{\mathrm{nr}}(\cN)
&=\frac12\|T\|_{2\to2}
\le d_{\mathrm{cen}}^{\mathrm{ea}}(\cN),
\end{aligned}
\label{eq:metric-relations}
\end{equation}
where $\|T\|_{2\to2}=s_1$ is the largest singular
value. Lemmas~\ref{lem:norm} and \ref{lem:center}
further give
\begin{equation}
\begin{aligned}
d_{\mathrm{cen}}^{\mathrm{ea}}(\cN)
&=\frac12\dn{\cN\circ P_0}\\
&=
\max\left\{
\frac{s_1}{2},
\frac{s_1+s_2+s_3}{4}
\right\}.
\end{aligned}
\label{eq:centered-error}
\end{equation}

The maximum output variations and deviations from
average states considered in Ref.~\cite{li2025a}
are related to the first two quantities in
Eq.~\eqref{eq:metric-comparison}, although the
trace-distance convention there omits the factor
$1/2$ used here. Quantitative comparisons must
therefore account for the normalization, the
underlying state set, and whether the measure
is a maximum or an average.

There is also a distinction between these
state-based quantities and the channel-label
leakage in Eq.~\eqref{eq:leak}. The latter compares
different candidate channels on the same probe
and allows a local share to retain input
information common to all candidates.
Likewise, typical performance under random
isometric encoding differs from optimization
over all encoders at fixed share dimensions.
The bound below concerns this fixed-dimension,
reference-assisted optimization.

\subsection{Normal form of complementary qubit channels}
\label{sec:normal-form}

Lemma~\ref{lem:center} reduces the simultaneous
approximation by replacer channels to minimizing
\[
\max_{X\in\{A,B\}}
\frac12\dn{\cN_X\circ P_0}
\]
over the encoding isometry. This objective is invariant
under input unitary conjugation and local output
unitaries: input conjugations commute with $P_0$,
while unitary pre- and postprocessing preserve the
diamond norm. We may therefore choose convenient
bases for the encoding input and the two shares.

Up to these basis changes, every admissible isometry has the two-parameter form established by Niu and Griffiths [Eqs.~(2.7) and (2.9) of Ref.~\cite{niu1999}], with complementary Bloch parameters corresponding to their Eqs.~(3.5)--(3.7). Their angles $(\zeta,\eta)$ are $(2\alpha,2\beta)$ in our notation. We retain the independent rank-two channel derivation for completeness.

\begin{lemma}[Canonical isometry]
\label{lem:normal}
For every isometry
$M:\CC^2\to\CC^2\otimes\CC^2$, there exist unitaries
$U_{\mathrm{in}}$, $U_A$, and $U_B$ such that
\[
(U_A\otimes U_B)M U_{\mathrm{in}}
=V_{\alpha\beta},
\]
where
\begin{equation}
\begin{aligned}
V_{\alpha\beta}\ket0
&=\cos\alpha\ket{00}+\sin\alpha\ket{11},\\
V_{\alpha\beta}\ket1
&=\cos\beta\ket{01}+\sin\beta\ket{10},
\end{aligned}
\label{eq:normalform}
\end{equation}
for  $\alpha,\beta\in \mathbb R$.
Writing $u=\alpha+\beta$ and $v=\beta-\alpha$,
the complementary channels induced by
$V_{\alpha\beta}$ have Bloch parameters
\begin{equation}
\begin{aligned}
T_A&=\operatorname{diag}
(\sin u,\sin v,\sin u\sin v),\\
\vec t_A&=(0,0,\cos u\cos v)^{\mathsf T},\\
T_B&=\operatorname{diag}
(\cos v,\cos u,\cos u\cos v),\\
\vec t_B&=(0,0,\sin u\sin v)^{\mathsf T}.
\end{aligned}
\label{eq:complement}
\end{equation}
\end{lemma}

\begin{proof}
The channel $\cN_A$ has a two-dimensional environment
$B$, so its Kraus rank is at most two.
The equivalence of conditions (iii) and (iv) in
Theorem~12 of Ref.~\cite{rsw2002}, together with
Eqs.~(17) and (18) therein, gives a two-parameter
normal form for such qubit channels.
After converting to the convention
\[
\cN_A(H)=\sum_{k=0}^1K_k H K_k^\dagger
\]
and relabeling the parameters, the Kraus operators
can be chosen as
\begin{equation}
K_0=
\begin{pmatrix}
\cos\alpha&0\\
0&\sin\beta
\end{pmatrix},
\qquad
K_1=
\begin{pmatrix}
0&\cos\beta\\
\sin\alpha&0
\end{pmatrix},
\label{eq:canonical-kraus}
\end{equation}
up to input and output unitary conjugations.

Two Kraus representations of the same channel
with the same number of operators are related
by unitary mixing, which corresponds to a unitary
change of basis in the environment. If the Kraus
rank is one, the representation can be padded
with a zero operator, and the corresponding
environment isometry can be extended to a
two-dimensional unitary. Thus the channel normal
form lifts to the claimed equivalence of
bipartite isometries.

In the environment basis $\ket0_B,\ket1_B$,
the Stinespring isometry associated with
Eq.~\eqref{eq:canonical-kraus} satisfies
\begin{align*}
V\ket0
&=K_0\ket0\otimes\ket0_B
  +K_1\ket0\otimes\ket1_B\\
&=\cos\alpha\ket{00}+\sin\alpha\ket{11},\\
V\ket1
&=K_0\ket1\otimes\ket0_B
  +K_1\ket1\otimes\ket1_B\\
&=\cos\beta\ket{01}+\sin\beta\ket{10}.
\end{align*}
This gives Eq.~\eqref{eq:normalform}.

To compute the complementary Bloch parameters,
write $c_\alpha=\cos\alpha$ and
$s_\alpha=\sin\alpha$, and use analogous notation
for $\beta$. Taking the partial trace over $B$
gives
\begin{equation}
\cN_A(\ket0\bra1)
=
c_\alpha s_\beta\ket0\bra1
+s_\alpha c_\beta\ket1\bra0.
\label{eq:canonical-coherence}
\end{equation}
Combining this expression with its adjoint and
using the definitions of $X$ and $Y$, we obtain
\begin{equation}
\begin{aligned}
\cN_A(X)
&=(c_\alpha s_\beta+s_\alpha c_\beta)X
=\sin u\,X,\\
\cN_A(Y)
&=(c_\alpha s_\beta-s_\alpha c_\beta)Y
=\sin v\,Y.
\end{aligned}
\label{eq:canonical-transverse}
\end{equation}
The computational-basis states have local outputs
\[
\begin{aligned}
\cN_A(\proj0)&=\operatorname{diag}(c_\alpha^2,s_\alpha^2),\\
\cN_A(\proj1)&=\operatorname{diag}(c_\beta^2,s_\beta^2).
\end{aligned}
\]
Their difference and sum yield
\begin{equation}
\begin{aligned}
\cN_A(Z)
&=\sin u\sin v\,Z,\\
\cN_A(I_2)
&=I_2+\cos u\cos v\,Z.
\end{aligned}
\label{eq:canonical-longitudinal}
\end{equation}
Eqs.~\eqref{eq:canonical-transverse}
and \eqref{eq:canonical-longitudinal}
determine $T_A$ and $\vec t_A$.

To obtain the complementary channel on $B$,
exchange the two shares in
Eq.~\eqref{eq:normalform}.
The image of $\ket0$ remains unchanged, while
the image of $\ket1$ takes the same canonical
form with $\beta$ replaced by $\pi/2-\beta$.
Consequently,
\[
(u,v)\longmapsto
\left(\frac\pi2-v,\frac\pi2-u\right).
\]
Substituting these transformed parameters into
the expressions for $T_A$ and $\vec t_A$
gives $T_B$ and $\vec t_B$ in
Eq.~\eqref{eq:complement}.
\end{proof}

The normal form includes rank-one and nonextremal boundary cases. For $\alpha=0$, $\beta=\pi/2$,
\[
V_{\alpha\beta}\ket\psi
=\ket\psi_A\otimes\ket0_B,
\]
so $\cN_A$ has rank one. The unital rank-two family is represented, up to basis choices, by $u=\pi/2$:
\[
T_A=\operatorname{diag}(1,\sin v,\sin v),
\qquad
\vec t_A=\vec0.
\]
Indeed, the corresponding channel is
\[
\cN_A
=
\frac{1+\sin v}{2}\,\id
+
\frac{1-\sin v}{2}\,\mathcal U_1,
\]
where $\mathcal U_1(H)=XHX$.
For $|\sin v|<1$ the rank is two; the endpoints are unitary.

The centered objective is invariant under these basis changes. For a fixed general family, however, the input rotation acts on the candidate outputs and can change $L(M;\mathfrak E)$; it must be retained in the unrestricted optimization.

\subsection{Exact minimax value}
\label{sec:minimax}

Using Lemma~\ref{lem:normal}, set
\[
x=|\sin u|,
\qquad
y=|\sin v|,
\qquad
(x,y)\in[0,1]^2.
\]
By Eq.~\eqref{eq:complement}, the singular values
of the two local Bloch matrices are, respectively,
\[
\{x,y,xy\}
\]
and
\[
\left\{
\sqrt{1-x^2},
\sqrt{1-y^2},
\sqrt{1-x^2}\sqrt{1-y^2}
\right\}.
\]
Conversely, every point $(x,y)\in[0,1]^2$ is
realized by a canonical isometry: choose
\begin{equation}
\begin{aligned}
u&=\arcsin x,
&v&=\arcsin y,\\
\alpha&=\frac{u-v}{2},
&\beta&=\frac{u+v}{2}.
\end{aligned}
\label{eq:inverse-parameters}
\end{equation}
Thus the square $[0,1]^2$ covers the full centered
optimization problem.

Since $xy\le\min\{x,y\}$, Lemma~\ref{lem:norm}
gives
\begin{equation}
\frac12\dn{\cN_A\circ P_0}
=
\max\left\{
\frac{x}{2},
\frac{y}{2},
\frac{x+y+xy}{4}
\right\}
\equiv g(x,y).
\label{eq:g}
\end{equation}
The corresponding expression for the other share is
\[
\frac12\dn{\cN_B\circ P_0}
=
g\!\left(\sqrt{1-x^2},\sqrt{1-y^2}\right).
\]
Accordingly, define
\begin{equation}
F(x,y)
=
\max\left\{
g(x,y),
g\!\left(\sqrt{1-x^2},\sqrt{1-y^2}\right)
\right\}.
\label{eq:minimax}
\end{equation}
The normal-form reduction and the realizability
of every $(x,y)$ imply
\begin{equation}
\inf_M\max_{X\in\{A,B\}}
\frac12\dn{\cN_X\circ P_0}
=
\min_{(x,y)\in[0,1]^2}F(x,y),
\label{eq:reduction}
\end{equation}
where the infimum is over all isometries
$M:\CC^2\to\CC^2\otimes\CC^2$.
We now solve this minimax problem exactly.

\begin{theorem}[Sharp simultaneous decoupling]
\label{thm:sharp}
For every isometry
$M:\CC^2\to\CC^2\otimes\CC^2$
and every pair of local states $\sigma_A,\sigma_B$,
\begin{equation}
\max_{X\in\{A,B\}}
\frac12\dn{\cN_X-\cR_{\sigma_X}}
\ge\kappa,
\label{eq:sharp-decoupling}
\end{equation}
where
\begin{equation}
\kappa
=
\frac{\sqrt{2\sqrt2-1}+\sqrt2-1}{4}.
\label{eq:sharp-constant}
\end{equation}
The bound is sharp. A symmetric isometry attains
half diamond distance $\kappa$ on both shares
at the centers $\sigma_X=\cN_X(I_2/2)$.
\end{theorem}

\begin{proof}
\emph{Reduction to the unit-circle arc.}
The function $g$ is symmetric in its arguments
and nondecreasing in each. For any
$(x,y)\in[0,1]^2$, set
\[
y_b=\sqrt{1-x^2}.
\]
If $y\ge y_b$, monotonicity gives
\[
g(x,y_b)\le g(x,y)\le F(x,y).
\]
If $y\le y_b$, then $\sqrt{1-y^2}\ge x$, and
\[
g(x,y_b)
\le
g\!\left(\sqrt{1-y^2},\sqrt{1-x^2}\right)
\le F(x,y),
\]
where the last inequality uses the symmetry of $g$.
Thus every point in the square has objective
value at least as large as the value of $g$
at some point on the arc $x^2+y^2=1$.

On the arc the complementary square roots exchange $x$ and $y$, giving
\[
F(x,y)=\max\{g(x,y),g(y,x)\}=g(x,y).
\]
Consequently,
\begin{equation}
\min_{(x,y)\in[0,1]^2}F(x,y)
=
\min_{\substack{x,y\ge0\\x^2+y^2=1}}g(x,y).
\label{eq:arc}
\end{equation}

\emph{The unique branch intersection.}
By symmetry, it suffices to consider
\[
x=\cos\theta,
\qquad
y=\sin\theta,
\qquad
0\le\theta\le\frac{\pi}{4}.
\]
Since $x\ge y$ on this interval,
\begin{equation}
g(\cos\theta,\sin\theta)
=
\max\{f_1(\theta),f_2(\theta)\},
\label{eq:branches}
\end{equation}
where
\begin{equation}
\begin{aligned}
f_1(\theta)&=\frac{\cos\theta}{2},\\
f_2(\theta)&=
\frac{\cos\theta+\sin\theta
+\cos\theta\sin\theta}{4}.
\end{aligned}
\label{eq:branch-functions}
\end{equation}
The first branch is strictly decreasing.
For the second,
\[
f_2'(\theta)
=
\frac{-\sin\theta+\cos\theta+\cos2\theta}{4},
\]
which is positive for $0\le\theta<\pi/4$.
Hence $f_2$ is strictly increasing on the interval.

At $\theta=0$,
\[
f_1(0)=\frac12>\frac14=f_2(0),
\]
whereas at $\theta=\pi/4$,
\[
f_1(\pi/4)=\frac{\sqrt2}{4}
<
\frac{\sqrt2+1/2}{4}
=f_2(\pi/4).
\]
The branches therefore intersect at a unique
point. Their upper envelope decreases before
this intersection and increases afterward,
so the minimum is attained where
\begin{equation}
\frac{x}{2}=\frac{x+y+xy}{4} \Longleftrightarrow
x=y+xy.
\label{eq:intersection}
\end{equation}

\emph{Optimal parameters and an attaining isometry.}
At the intersection, set $q=xy=x-y$.
The circle constraint gives
\[
1=x^2+y^2=(x-y)^2+2xy=q^2+2q.
\]
Since $q\ge0$, the admissible root is
$q=\sqrt2-1$.
Writing $p=x+y$, we also have
\[
p^2=x^2+y^2+2xy=1+2q=2\sqrt2-1.
\]
Thus
\begin{equation}
\begin{aligned}
q&=\sqrt2-1,
&p&=\sqrt{2\sqrt2-1},\\
x_*&=\frac{p+q}{2},
&y_*&=\frac{p-q}{2},
\end{aligned}
\label{eq:optimal-coordinates}
\end{equation}
and the minimum value is
\[
g(x_*,y_*)=\frac{x_*}{2}=\kappa.
\]

Let $\theta_*=\arccos x_*$ and choose
\begin{equation}
\begin{aligned}
u_*&=\frac{\pi}{2}-\theta_*,
&v_*&=\theta_*,\\
\alpha_*&=\frac{\pi}{4}-\theta_*,
&\beta_*&=\frac{\pi}{4}.
\end{aligned}
\label{eq:optimal}
\end{equation}
Define $V_*=V_{\alpha_*\beta_*}$.
These parameters satisfy
$\sin u_*=x_*$ and $\sin v_*=y_*$,
so they realize the minimizing point.
Moreover, exchanging the shares sends
$\beta$ to $\pi/2-\beta$ and leaves
$\beta_*=\pi/4$ unchanged. The isometry $V_*$
is therefore symmetric under share exchange.

Substituting Eq.~\eqref{eq:optimal} into
Eq.~\eqref{eq:complement}, both local channels
have the same Bloch parameters:
\begin{equation}
T_*=\operatorname{diag}(x_*,y_*,q),
\qquad
\vec t_*=(0,0,q)^{\mathsf T}.
\label{eq:optimal-bloch}
\end{equation}
Since $x_*=y_*+q$, we have
$x_*+y_*+q=2x_*$.
Lemma~\ref{lem:norm} then gives
\begin{equation}
\begin{aligned}
\frac12\dn{\cN_X\circ P_0}
&=
\max\left\{
\frac{x_*}{2},
\frac{x_*+y_*+q}{4}
\right\}\\
&=\frac{x_*}{2}
=\kappa,
\qquad X\in\{A,B\}.
\end{aligned}
\label{eq:achieved}
\end{equation}
Thus the centered minimum is attained
simultaneously on both shares.

\emph{Extension to arbitrary centers.}
For any encoding and any local states
$\sigma_A,\sigma_B$, Lemma~\ref{lem:center}
implies
\begin{align}
\max_X\frac12\dn{\cN_X-\cR_{\sigma_X}}
&\ge
\max_X\frac12\dn{\cN_X\circ P_0}
\nonumber\\
&\ge
\min_{(x,y)\in[0,1]^2}F(x,y)
=\kappa.
\label{eq:arbitrary-center-bound}
\end{align}
For $V_*$ and
$\sigma_X=\cN_X(I_2/2)$, the first inequality
is an equality, and Eq.~\eqref{eq:achieved}
shows that both local distances equal $\kappa$.
This proves the bound and its sharpness.
\end{proof}

The constant $\kappa$ is the unavoidable simultaneous decoupling error for two qubit shares. Even with independently optimized replacer centers, at least one local channel has half diamond distance at least $\kappa$. The symmetric encoder $V_*$ attains this value on both shares.

\begin{figure*}[tb]
\centering
\begin{minipage}{.46\textwidth}\centering
\begin{tikzpicture}\begin{axis}[width=.95\linewidth,height=5cm,axis equal image,xmin=0,xmax=1,ymin=0,ymax=1,xlabel={(a)\ \ $x$},ylabel={$y$},grid=major]
\addplot[blue,domain=0:90,samples=80]({cos(x)},{sin(x)});
\addplot[black,dashed,domain=0:1]{x/(1+x)};
\addplot[only marks,mark=*] coordinates{(.883203506,.468989944)};
\node at (axis cs:.68,.57){$V_*$};
\end{axis}\end{tikzpicture}
\end{minipage}\hfill
\begin{minipage}{.49\textwidth}\centering
\begin{tikzpicture}\begin{axis}[width=.95\linewidth,height=5cm,xmin=0,xmax=45,ymin=.25,ymax=.51,xlabel={(b)\ \ $\theta$ (deg)},ylabel={Half-norm branches},grid=major]
\addplot[blue,domain=0:45]{cos(x)/2};
\addplot[black,dashed,domain=0:45]{(cos(x)+sin(x)+cos(x)*sin(x))/4};
\addplot[only marks,mark=*] coordinates{(27.96875154,.441601753)};
\node at (axis cs:31,.48){$\kappa$};
\end{axis}\end{tikzpicture}
\end{minipage}
\caption{Geometry of the sharp minimax problem.
(a) The balanced-share arc $x^2+y^2=1$
(solid) and the branch-intersection curve
$y=x/(1+x)$ (dashed).
Their intersection determines the optimal
isometry $V_*$.
(b) The decreasing branch $f_1(\theta)$
(solid) and the increasing branch $f_2(\theta)$
(dashed). The minimum of their upper envelope
occurs at $\theta_*\simeq27.96875^\circ$,
where both branches equal
$\kappa\simeq0.441601753$.
All curves are drawn from the analytic expressions.}
\label{fig:branches}
\end{figure*}
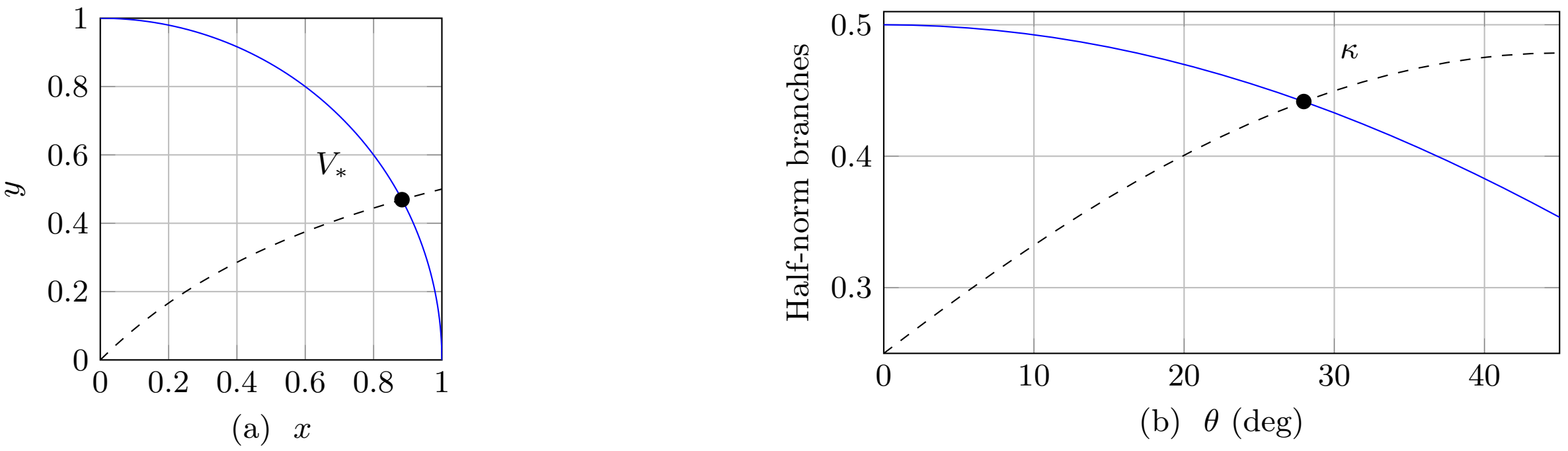

Numerically, the optimal parameters are
\[
x_*\simeq0.883203506,
\qquad
y_*\simeq0.468989944,
\]
with
\[
\theta_*\simeq27.96875154^\circ,
\qquad
\kappa\simeq0.441601753.
\]
Along the arc parametrized by
$0\le\theta\le\pi/4$, the best unassisted
pure-state probe attains the half trace norm
$f_1(\theta)$, whereas a Bell probe attains
the upper envelope
$\max\{f_1(\theta),f_2(\theta)\}$.
At $\theta=\theta_*$, both probes are optimal.
For $\theta>\theta_*$, the second branch dominates,
and reference assistance gives a strict increase
in the centered distinguishability.
Figure~\ref{fig:branches} illustrates the arc
reduction and the branch intersection.
\section{Depolarizing families and encoding resources}
\label{sec:resources}

Theorem~\ref{thm:sharp} determines the smallest
simultaneous decoupling error for two qubit shares.
For depolarizing families, every pairwise channel
difference is proportional to $P_0$, so this result
directly determines the optimal label leakage.
It also separates the effects of the observer's reference
and the encoder's local dimensions.

\subsection{Reference-assisted optimum}
\label{sec:ea}

For a nonempty parameter set $S\subseteq[0,1]$,
consider the depolarizing family
\begin{equation}
\mathfrak P_S=\{\mathcal P_s:s\in S\},
\quad
\mathcal P_s=(1-s)\id+s\cR_{I_2/2}.
\label{eq:depolarizing-family}
\end{equation}
Write
\[
\operatorname{diam}S=\sup_{s,t\in S}|s-t|.
\]
The set $S$ need not be finite or closed; pairwise
optimizations are understood as suprema.

\begin{theorem}[Depolarizing families]
\label{thm:depolarizing}
For two qubit shares,
\begin{equation}
L_*^{2,2}(\mathfrak P_S)
=
\kappa\,\operatorname{diam}S.
\label{eq:depolarizing}
\end{equation}
The isometry $V_*$ defined in Eq.~\eqref{eq:optimal}
is optimal for every nonempty $S\subseteq[0,1]$.
In particular,
\begin{equation}
L_*^{2,2}(\{\id,\mathcal P_s\})=\kappa s.
\label{eq:depolarizing-pair}
\end{equation}
\end{theorem}

\begin{proof}
Since
\[
\mathcal P_s-\mathcal P_t=-(s-t)P_0,
\]
absolute homogeneity of the diamond norm gives,
for any fixed encoding,
\begin{equation}
L(M;\mathfrak P_S)
=
\operatorname{diam}S\,
\max_{X\in\{A,B\}}
\frac12\dn{\cN_X\circ P_0}.
\label{eq:depolarizing-factorization}
\end{equation}
Theorem~\ref{thm:sharp}, with the centers
$\sigma_X=\cN_X(I_2/2)$, bounds the second factor
below by $\kappa$. Eq.~\eqref{eq:achieved}
shows that $V_*$ attains this value on both shares.
Minimizing over encoders proves the result.
If $S$ is a singleton, its diameter and the leakage
both vanish.
\end{proof}

\textit{A common bias and optimal probes.} The same argument applies when all candidates
contain a common nonunital contribution.
Fix $0<\eta<1$ and
$\tau\in\mathcal D(\CC^2)$ with $\tau\ne I_2/2$,
and define
\[
\mathcal B_s=(1-\eta)\mathcal P_s+\eta\cR_\tau.
\]
Every $\mathcal B_s$ is nonunital, but the common
replacer term cancels in pairwise differences:
\[
\mathcal B_s-\mathcal B_t
=-(1-\eta)(s-t)P_0.
\]
Consequently,
\begin{equation}
L_*^{2,2}(\{\mathcal B_s:s\in S\})
=
(1-\eta)\kappa\,\operatorname{diam}S,
\label{eq:biased-depolarizing}
\end{equation}
again attained by $V_*$.
For example, $\eta=0.2$, $\tau=\proj0$, and
$S=\{0,0.1\}$ give optimal leakage
approximately $0.035328140$.

The optimal probes are explicit.
At $V_*$, both centered local maps have Pauli
eigenvalues $(x_*,y_*,q)$, where $q=\sqrt2-1$.
Substituting $x_*=y_*+q$ into
Eq.~\eqref{eq:coefficients} gives the eigenvalues
of the normalized Choi operator
\[
J_X=(\id_2\otimes(\cN_X\circ P_0))
(\proj{\Omega_2})
\]
in the Bell basis:
\[
\left(\frac{x_*}{2},\,0,\,-\frac q2,\,
-\frac{y_*}{2}\right).
\]
Its trace norm is $x_*=2\kappa$.
A pure qubit probe along the largest right
singular direction of $T_*$ attains the same
output trace norm. Thus, for a pair $s,t$ in
the biased family, both a Bell probe and this
unassisted pure probe attain half trace distance
\[
(1-\eta)|s-t|\kappa.
\]
Thus an unassisted probe already attains the worst-case
leakage at the reference-assisted optimal encoding.

\subsection{Discrimination without a reference}
\label{sec:noref}

Keeping the family and share dimensions fixed, suppose
the observer prepares a state on $Q$ and measures one
share without retaining a reference. The leakage is then
\begin{equation}
L_{\mathrm{nr}}(M;\mathfrak E)
=
\max_{X\in\{A,B\}}
\sup_{\lambda,\nu}
\sup_{\rho\in\mathcal D(Q)}
\frac12
\tn{(\cN_X\circ\Delta_{\lambda\nu})(\rho)}.
\label{eq:nr-leakage}
\end{equation}
Its optimum over the same admissible isometries is
\begin{equation}
L_{*,\mathrm{nr}}^{d_A,d_B}(\mathfrak E)
=
\inf_{M^\dagger M=I_{Q'}}
L_{\mathrm{nr}}(M;\mathfrak E).
\label{eq:nr-optimum}
\end{equation}

\begin{proposition}[Unassisted optimum]
\label{prop:noref}
For the identity and a depolarizing channel,
\begin{equation}
L_{*,\mathrm{nr}}^{2,2}
(\{\id,\mathcal P_s\})
=
\frac{s}{2\sqrt2},
\qquad 0\le s\le1.
\label{eq:noref}
\end{equation}
The value is attained by $V_{0,\pi/4}$.
\end{proposition}

\begin{proof}
For a state $\rho(\vec r)$, the local translation
cancels in the centered difference:
\[
\cN_X(\rho(\vec r))-\cN_X(I_2/2)
=
\frac12(T_X\vec r)\cdot\vec{\sigma}.
\]
Since $\id-\mathcal P_s=sP_0$ and the eigenvalues
of $\vec v\cdot\vec{\sigma}$ are
$\pm\|\vec v\|_2$, the half trace distance
between the two local candidate outputs is
\[
\frac{s}{2}\|T_X\vec r\|_2.
\]
Maximizing over the Bloch ball therefore gives
\[
L_{\mathrm{nr}}(M;\{\id,\mathcal P_s\})
=
\frac{s}{2}\max_X\|T_X\|_{2\to2}.
\]

Using the complementary singular values from
Eq.~\eqref{eq:complement}, we obtain
\begin{equation}
\begin{aligned}
\max_X\|T_X\|_{2\to2}
&=
\max\left\{
x,y,\sqrt{1-x^2},\sqrt{1-y^2}
\right\}\\
&\ge\frac1{\sqrt2}.
\end{aligned}
\label{eq:singular-direction}
\end{equation}
The lower bound follows from
$x^2+(1-x^2)=1$.
Equality requires both $x$ and $\sqrt{1-x^2}$
to be at most $1/\sqrt2$, which forces
$x=1/\sqrt2$. The same argument gives
$y=1/\sqrt2$.

These values are realized by $u=v=\pi/4$,
or equivalently $\alpha=0$ and $\beta=\pi/4$.
Thus $V_{0,\pi/4}$ attains the lower bound.
For $s=0$, both candidate channels coincide
and every encoding has zero leakage.
\end{proof}

The unassisted optimum and the reference-assisted
optimum involve different encoders when $s>0$.
Indeed, applying Eq.~\eqref{eq:g} to
$V_{0,\pi/4}$ gives
\begin{equation}
L(V_{0,\pi/4};\{\id,\mathcal P_s\})
=
\frac{s}{4}\left(\sqrt2+\frac12\right).
\label{eq:assisted-at-nr-optimum}
\end{equation}
For $s>0$, this exceeds both its unassisted leakage
$s/(2\sqrt2)$ and the reference-assisted optimum
$\kappa s$. Thus the availability of a reference
changes the encoder that minimizes leakage.

After reoptimizing the encoder to $V_*$,
however, the Bell probe and a pure probe along
the largest singular direction are equally
effective:
\begin{equation}
L_{\mathrm{nr}}(V_*;\{\id,\mathcal P_s\})
=
L(V_*;\{\id,\mathcal P_s\})
=
\kappa s.
\label{eq:probe-equality-at-optimum}
\end{equation}
There is no contradiction: the two resource settings
minimize different objectives over the encoders.

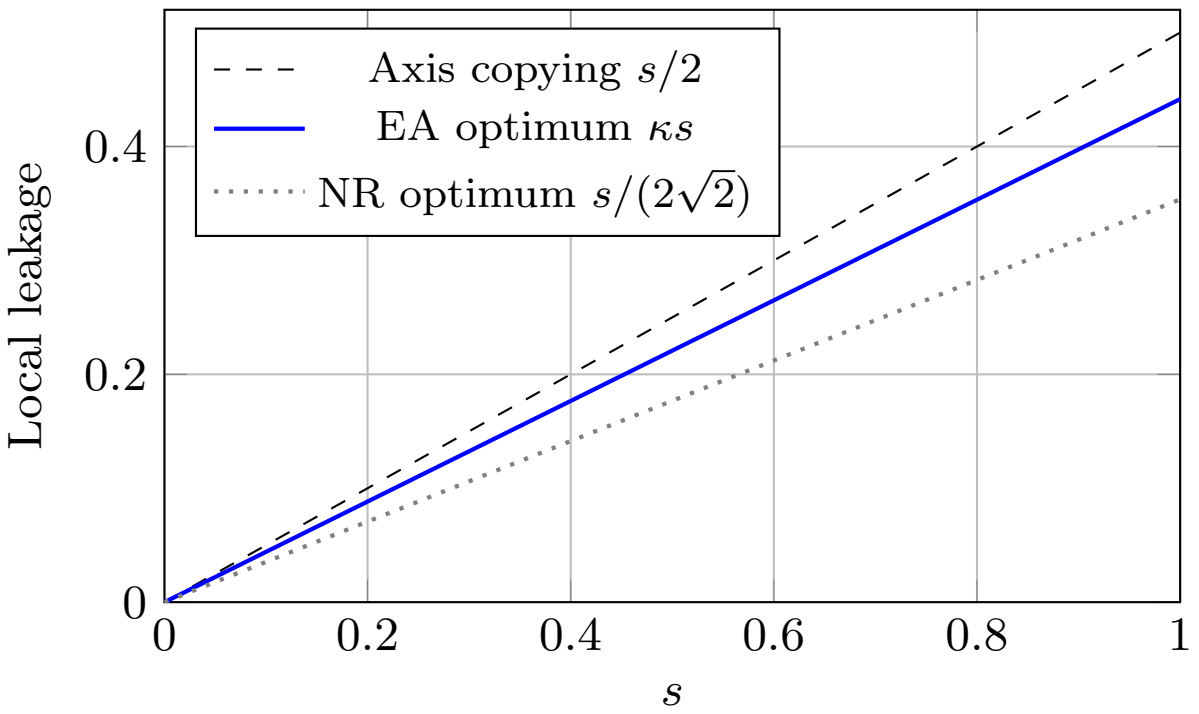
\begin{figure}[tb]
\centering
\begin{tikzpicture}\begin{axis}[width=.96\linewidth,height=5.5cm,xmin=0,xmax=1,ymin=0,ymax=.52,xlabel={$s$},ylabel={Local leakage},legend pos=north west,legend style={font=\footnotesize},grid=major]
\addplot[black,dashed,domain=0:1]{0.5*x};\addlegendentry{Axis copying $s/2$}
\addplot[blue,thick,domain=0:1]{0.441601752956763*x};\addlegendentry{EA optimum $\kappa s$}
\addplot[gray,dotted,thick,domain=0:1]{0.353553390593274*x};\addlegendentry{NR optimum $s/(2\sqrt2)$}
\end{axis}\end{tikzpicture}
\caption{Leakage benchmarks for the pair
$\{\id,\mathcal P_s\}$ with two qubit shares.
The dashed curve gives the leakage $s/2$
of an axis-copying encoder, which is the same
with and without a reference.
The solid and dotted curves give the separately
optimized reference-assisted (EA) and unassisted
(NR) leakages, $\kappa s$ and $s/(2\sqrt2)$,
attained by $V_*$ and $V_{0,\pi/4}$, respectively.}
\label{fig:benchmark}
\end{figure}

For comparison, the axis-copying encoder
$M_{\vec e_z}$, with
$\vec e_z=(0,0,1)^{\mathsf T}$, has local
singular values $\{1,0,0\}$.
Its leakage is $s/2$ with or without a reference.
Relative to axis copying, $V_*$ reduces the
reference-assisted leakage by
\[
1-2\kappa\simeq11.68\%
\]
for every $s>0$.
Table~\ref{tab:benchmark} compares the three
encoders at $s=0.1$, and
Figure~\ref{fig:benchmark} shows the corresponding
analytic benchmarks as the noise strength varies.

\begin{table}[tb]
\caption{
Leakage for the pair $\{\id,\mathcal P_{0.1}\}$
with two qubit shares.
EA denotes reference-assisted discrimination,
and NR denotes discrimination without a reference.
The entries are the worst-share half diamond
distances and optimized half trace distances,
respectively, for each fixed encoder.
}
\label{tab:benchmark}
\begin{ruledtabular}
\begin{tabular}{lrr}
Encoding & EA & NR\\
Axis copying $M_{\vec e_z}$
& 0.050000000 & 0.050000000\\
$V_{0,\pi/4}$ (NR optimal)
& 0.047855339 & 0.035355339\\
$V_*$ (EA optimal)
& 0.044160175 & 0.044160175
\end{tabular}
\end{ruledtabular}
\end{table}
\subsection{Increasing the share dimensions}
\label{sec:dimensions}
For $d_A,d_B\ge2$, define
\begin{equation}
\kappa_{d_A,d_B}=\inf_{\substack{M:\CC^2\to\CC^{d_A}\otimes\CC^{d_B}\\M^\dagger M=I}}
\max_X\tfrac12\dn{\cN_XP_0}.
\end{equation}
The same difference-map argument gives $L_*^{d_A,d_B}(\{\id,\mathcal P_s\})=s\kappa_{d_A,d_B}$. For local isometric embeddings $V_X:\CC^{d_X}\to\CC^{d'_X}$, the enlarged encoder $M'=(V_A\otimes V_B)M$ has local channels
\[
\cN'_X(H)=V_X\cN_X(H)V_X^\dagger.
\]
Isometric conjugation preserves all nonzero singular values and hence the trace norm, also after adjoining a reference. Therefore $\kappa_{d'_A,d'_B}\le\kappa_{d_A,d_B}$ whenever $d'_X\ge d_X$. Appendix~\ref{app:higher} proves
\begin{equation}
\begin{gathered}
c(2;d_A,d_B)\le\kappa_{d_A,d_B}\le\kappa,\\
c(d;d_A,d_B)=\frac12\sqrt{\left(1-\frac1d\right)\left(\frac1{d_A}+\frac1{d_B}\right)}.
\end{gathered}
\label{eq:purity-constant}
\end{equation}
To improve strictly on two qubit shares, give each party an orthogonal erasure level $\ket e$ and use
\begin{equation}
M_e\ket\psi=\frac{\ket\psi_A\ket e_B+\ket e_A\ket\psi_B}{\sqrt2}.
\end{equation}
The two branches are orthogonal, so $M_e^\dagger M_e=I$. A local observer receives the logical qubit with probability $1/2$ and the orthogonal erasure flag with probability $1/2$. The two events are locally distinguishable. Both local channels are
\begin{equation}
\cN_e(H)=\tfrac12H\oplus\tfrac12\Tr(H)\proj e,
\qquad \cN_eP_0=\tfrac12P_0\oplus0.
\end{equation}
Lemma~\ref{lem:norm} gives $\dn{P_0}=3/2$, so the leakage is $3/8$. Consequently,
\begin{equation}
\frac1{2\sqrt3}\le\kappa_{3,3}\le\frac38<\kappa_{2,2}.
\end{equation}
The upper bound $3/8$ also holds when both shares have dimension at least three. The value includes both the qubit and erasure outcomes. We do not claim that this construction is optimal.

\section{Approximation guarantees for general families}
\label{sec:width}

For general families, the pairwise differences need not
be proportional to $P_0$, so the decoupling constant
alone does not determine the optimum. We instead
optimize the axis-copying construction of
Sec.~\ref{sec:exact} and compare it with all isometric
encoders into two qubit shares.

Throughout this section, the candidate channels
have a common finite-dimensional input $Q$ and
qubit output $Q'$, and both shares are qubits:
\[
\dim Q<\infty,
\qquad
\dim Q'=d_A=d_B=2.
\]
The input dimension remains otherwise unrestricted.

\subsection{Axis width and optimal leakage}
\label{sec:axis-width}

For a label pair $j=(\lambda,\nu)$, including
$\lambda=\nu$, write
$\Delta_j=\Delta_{\lambda\nu}$.
Given a unit vector $\vec n\in\mathbb R^3$,
define the Hermitian operator on $Q$
\begin{equation}
G_j(\vec n)
=
\Delta_j^\dagger(\vec n\cdot\vec{\sigma})
\label{eq:axis-observable}
\end{equation}
and the associated directional quantity
\begin{equation}
h_j(\vec n)=\frac12\on{G_j(\vec n)}.
\label{eq:axis-distance}
\end{equation}
The axis width of the family is
\begin{equation}
w(\mathfrak E)
=
\min_{\|\vec n\|_2=1}
\sup_j h_j(\vec n).
\label{eq:width}
\end{equation}
This minimum exists and, as shown below, equals the
best axis-copying leakage.

For the encoder $M_{\vec n}$ defined in
Eq.~\eqref{eq:copy}, both local channels equal
$\cN_{\vec n}$.
Equation~\eqref{eq:axis} and trace annihilation
of $\Delta_j$ give, for every $H\in\mathcal L(Q)$,
\begin{equation}
\begin{aligned}
(\cN_{\vec n}\circ\Delta_j)(H)
&=
\frac12
\Tr[(\vec n\cdot\vec{\sigma})\Delta_j(H)]Z\\
&=
\Tr[G_j(\vec n)H]\frac Z2.
\end{aligned}
\label{eq:axis-map}
\end{equation}
The input enters this difference only through the
functional $H\mapsto\Tr[G_j(\vec n)H]$.

To evaluate its diamond norm, let $R$ be an
arbitrary reference system and
$S\in\mathcal L(R\otimes Q)$.
The reference-extended output is
\[
\Tr_Q[(I_R\otimes G_j(\vec n))S]
\otimes\frac Z2.
\]
For every operator $U$ on $R$ with
$\|U\|_\infty\le1$,
\[
\left|
\Tr[(U^\dagger\otimes G_j(\vec n))S]
\right|
\le
\|G_j(\vec n)\|_\infty\|S\|_1.
\]
Trace-norm duality, together with
$\|Z/2\|_1=1$, therefore bounds the output
trace norm by
$\|G_j(\vec n)\|_\infty\|S\|_1$.

This bound is attained without a reference:
choose an eigenstate of $G_j(\vec n)$ whose
eigenvalue has the largest absolute value.
Its output under Eq.~\eqref{eq:axis-map}
has trace norm $\|G_j(\vec n)\|_\infty$.
Consequently,
\begin{equation}
\frac12\dn{\cN_{\vec n}\circ\Delta_j}
=
h_j(\vec n).
\label{eq:axis-equality}
\end{equation}
Since the two shares have identical local
channels, it follows that
\begin{equation}
L(M_{\vec n};\mathfrak E)=\sup_jh_j(\vec n).
\label{eq:axis-leakage}
\end{equation}
Hence $w(\mathfrak E)$ is precisely the optimal
leakage within the axis-copying class.
Equation~\eqref{eq:axis-equality} also shows that
reference assistance does not increase the
pairwise leakage of any fixed axis-copying encoder.

The minimum is attained even for an infinite family.
Each channel adjoint
is positive and unital, and therefore contracts
the operator norm on Hermitian operators.
For unit vectors $\vec n$ and $\vec n'$,
\begin{align}
|h_j(\vec n)-h_j(\vec n')|
&\le
\frac12
\on{\Delta_j^\dagger
((\vec n-\vec n')\cdot\vec{\sigma})}
\nonumber\\
&\le
\|(\vec n-\vec n')\cdot\vec{\sigma}\|_\infty
\nonumber\\
&=
\|\vec n-\vec n'\|_2.
\label{eq:axis-lipschitz}
\end{align}
This estimate is uniform over label pairs,
so $\sup_jh_j$ is also $1$-Lipschitz.
It therefore attains its minimum on the compact
unit sphere. In particular,
Theorem~\ref{thm:exact} implies that
$w(\mathfrak E)=0$ exactly when the family is
exactly maskable.

When the original input is also a qubit,
the directional quantity has a simple Bloch
representation. Using Eq.~\eqref{eq:affine},
\begin{equation}
G_j(\vec n)
=
(\vec n^{\mathsf T}\vec b_j)I_2
+
(S_j^{\mathsf T}\vec n)\cdot\vec{\sigma}.
\label{eq:axis-observable-bloch}
\end{equation}
Its eigenvalues are
$\vec n^{\mathsf T}\vec b_j
\pm\|S_j^{\mathsf T}\vec n\|_2$, giving
\begin{equation}
h_j(\vec n)
=
\frac12\left(
|\vec n^{\mathsf T}\vec b_j|
+\|S_j^{\mathsf T}\vec n\|_2
\right).
\label{eq:blochwidth}
\end{equation}
Thus, for qubit inputs, evaluating the leakage
of an axis-copying encoder requires only the
Bloch parameters of the candidate differences.

To compare axis copying with arbitrary isometries, we
use the fact that at least one complementary channel
has a singular value of at least $1/\sqrt2$.

\begin{theorem}[Axis-approximation guarantee]
\label{thm:width}
For any channel family with a common
finite-dimensional input and qubit output,
the optimal leakage with two qubit shares
satisfies
\begin{equation}
\frac{w(\mathfrak E)}{\sqrt2}
\le
L_*^{2,2}(\mathfrak E)
\le
w(\mathfrak E).
\label{eq:widthbound}
\end{equation}
\end{theorem}

\begin{proof}
Choosing an axis that attains the minimum in
Eq.~\eqref{eq:width} and applying
Eq.~\eqref{eq:axis-leakage} gives the upper bound.

For the lower bound, fix an arbitrary encoding.
Equation~\eqref{eq:singular-direction} guarantees
a share $X$ whose local Bloch matrix has largest
singular value
\[
\xi=\|T_X\|_{2\to2}\ge\frac1{\sqrt2}.
\]
Choose corresponding unit left and right
singular vectors $\vec a$ and $\vec n$, so that
\[
\vec a^{\mathsf T}T_X=\xi\vec n^{\mathsf T}.
\]
Postprocess this share by measuring
$\vec a\cdot\vec{\sigma}$ and recording the two
outcomes in the computational basis. This
CPTP map is precisely $\cN_{\vec a}$ from
Eq.~\eqref{eq:axis}.

For any $H\in\mathcal L(Q)$, the difference
$\Delta_j(H)$ is a traceless qubit operator,
so it has the unique representation
\[
\Delta_j(H)=\frac12\vec v\cdot\vec{\sigma},
\qquad \vec v\in\CC^3.
\]
The vector $\vec v$ is real when $H$ is
Hermitian. Since the difference is traceless,
the translation of $\cN_X$ makes no contribution.
Therefore
\begin{equation}
\begin{aligned}
(\cN_{\vec a}\circ\cN_X\circ\Delta_j)(H)
&=\frac12(\vec a^{\mathsf T}T_X\vec v)Z\\
&=\frac{\xi}{2}(\vec n^{\mathsf T}\vec v)Z\\
&=\xi(\cN_{\vec n}\circ\Delta_j)(H).
\end{aligned}
\label{eq:measurement}
\end{equation}
This identity holds on the entire input
operator space and hence also after adjoining
an arbitrary reference.

By diamond-norm contraction under CPTP
postprocessing and Eq.~\eqref{eq:axis-equality},
\begin{align}
\frac12\dn{\cN_X\circ\Delta_j}
&\ge
\frac12
\dn{\cN_{\vec a}\circ\cN_X\circ\Delta_j}
\nonumber\\
&=\xi h_j(\vec n).
\label{eq:directional-lower-bound}
\end{align}
The share $X$ and direction $\vec n$ depend
only on the encoding, not on the label pair.
Taking the supremum over all pairs therefore gives
\[
L(M;\mathfrak E)
\ge
\xi\sup_jh_j(\vec n)
\ge
\frac{w(\mathfrak E)}{\sqrt2}.
\]
The argument does not restrict the original
input dimension, because the singular vectors
belong to the encoder's qubit local channel.
Finally, minimizing over $M$ proves the lower bound.
\end{proof}

Theorem~\ref{thm:width} shows that optimizing a
single axis produces an encoder whose leakage
is at most $\sqrt2$ times the unrestricted
isometric optimum with two qubit shares.
Preparation-channel families in
Sec.~\ref{sec:sharpness} establish that the factor is sharp.

For the depolarizing pair
$\{\id,\mathcal P_s\}$, every direction satisfies
$h(\vec n)=s/2$, so $w=s/2$.
When $s>0$, the exact value from
Theorem~\ref{thm:depolarizing} lies strictly
between the general bounds:
\[
\frac{s}{2\sqrt2}<\kappa s<\frac{s}{2}.
\]
For finite families with qubit inputs,
Appendix~\ref{app:certificate} gives additional
bounds based on the singular values of the
matrix $C$.

\subsection{Finite-grid optimization and certification}
\label{sec:grid}

The axis optimization is over the unit sphere. Although
this domain is nonconvex, the Lipschitz estimate in
Eq.~\eqref{eq:axis-lipschitz} gives an explicit error bound
for a finite directional search.

\begin{proposition}[Directional grid certificate]
\label{prop:grid}
For a finite candidate family, let
\[
f(\vec n)=\max_j h_j(\vec n),
\qquad \vec n\in S^2.
\]
Let $\mathcal G_\delta\subset S^2$ be a finite
Euclidean $\delta$-net: every point of $S^2$
lies within Euclidean distance $\delta$ of
at least one point in $\mathcal G_\delta$.
Define
\[
\widehat w
=
\min_{\vec n\in\mathcal G_\delta}f(\vec n),
\qquad
\widehat{\vec n}\in
\operatorname*{arg\,min}_{\vec n\in\mathcal G_\delta}
f(\vec n).
\]
Then the selected axis-copying encoder satisfies
\[
L(M_{\widehat{\vec n}};\mathfrak E)=\widehat w,
\]
and
\begin{equation}
\max\{0,\widehat w-\delta\}
\le w(\mathfrak E)\le\widehat w.
\label{eq:grid-width-certificate}
\end{equation}
Moreover,
\begin{equation}
\begin{aligned}
\frac{\max\{0,\widehat w-\delta\}}{\sqrt2}
&\le L_*^{2,2}(\mathfrak E)\le\widehat w,\\
\widehat w
&\le\sqrt2\,L_*^{2,2}(\mathfrak E)+\delta.
\end{aligned}
\label{eq:grid-leak-certificate}
\end{equation}
\end{proposition}

\begin{proof}
Each $h_j$ is $1$-Lipschitz by
Eq.~\eqref{eq:axis-lipschitz}, and their finite
maximum $f$ has the same property.
Let $\vec n_*$ attain $w(\mathfrak E)$,
and choose $\vec n_g\in\mathcal G_\delta$
such that $\|\vec n_g-\vec n_*\|_2\le\delta$.
Then
\[
w(\mathfrak E)
\le\widehat w
\le f(\vec n_g)
\le f(\vec n_*)+\delta
=w(\mathfrak E)+\delta.
\]
Combining this estimate with nonnegativity
gives Eq.~\eqref{eq:grid-width-certificate}.
Theorem~\ref{thm:width} then yields
Eq.~\eqref{eq:grid-leak-certificate}.
Finally, Eq.~\eqref{eq:axis-leakage} identifies
$\widehat w$ with the leakage attained by
$M_{\widehat{\vec n}}$.
\end{proof}

\textit{A concrete grid and its computational cost.} 
One convenient construction uses polar angles
$\theta_j=j\pi/m$, $0\le j\le m$, and azimuthal
angles $\phi_k=k\pi/m$, $0\le k<2m$, with
\[
\vec n_{jk}
=
\begin{pmatrix}
\sin\theta_j\cos\phi_k\\
\sin\theta_j\sin\phi_k\\
\cos\theta_j
\end{pmatrix}.
\]
Removing duplicate poles gives $2m(m-1)+2$ directions. Rounding each angle incurs error at most $\pi/(2m)$, so a meridian-and-parallel path has length at most $\pi/m$. Euclidean distance is no larger, yielding a $\delta$-net with $\delta=\pi/m$.

Thus a prescribed directional discretization
error $\eta>0$ is ensured by choosing an integer
\[
m\ge
\max\left\{2,\left\lceil\frac{\pi}{\eta}\right\rceil\right\}.
\]
If a sharper Lipschitz constant $K$ is known
for $f$, the same proof replaces each
discretization term $\delta$ in
Eqs.~\eqref{eq:grid-width-certificate}
and \eqref{eq:grid-leak-certificate}
by $K\delta$.

For $N$ candidate channels with qubit inputs,
each directional evaluation uses the
$N(N-1)/2$ pairwise Bloch expressions in
Eq.~\eqref{eq:blochwidth}.
The resulting direct enumeration requires
$O(N^2\eta^{-2})$ arithmetic operations,
without a diamond-norm optimization at each
grid point.

For input dimension $d$, one may first
precompute the three operators
$\Delta_j^\dagger(\sigma_a)$ for each pair.
Evaluating a direction then requires assembling
a $d\times d$ Hermitian matrix and computing
its operator norm. Using dense eigenvalue
routines gives an arithmetic cost of
$O(N^2d^3\eta^{-2})$, excluding preprocessing
and input-reading costs. These estimates also
exclude the bit complexity of rigorous
high-precision evaluation.

The resulting certificate is global and additive,
but fine grids can be costly. A fixed additive tolerance
does not ensure a small relative error when
$w(\mathfrak E)$ is near zero.

\textit{Certified function evaluation.} 
Proposition~\ref{prop:grid} assumes exact evaluation
of $f$ at the grid points.
Suppose instead that computed values
$\widetilde f$ satisfy a certified uniform bound
\[
|\widetilde f(\vec n)-f(\vec n)|
\le\epsilon_{\mathrm{ev}}
\qquad
(\vec n\in\mathcal G_\delta).
\]
Let
\[
\widetilde w
=
\min_{\vec n\in\mathcal G_\delta}
\widetilde f(\vec n),
\qquad
\widetilde{\vec n}\in
\operatorname*{arg\,min}_{\vec n\in\mathcal G_\delta}
\widetilde f(\vec n).
\]
Then
\begin{equation}
\begin{aligned}
\max\{0,\widetilde w-\epsilon_{\mathrm{ev}}-\delta\}
&\le w(\mathfrak E)
\le\widetilde w+\epsilon_{\mathrm{ev}},\\
L(M_{\widetilde{\vec n}};\mathfrak E)
&\le\widetilde w+\epsilon_{\mathrm{ev}}.
\end{aligned}
\label{eq:grid-evaluation-error}
\end{equation}
Indeed, the exact and computed grid minima
differ by at most $\epsilon_{\mathrm{ev}}$,
and the true objective at the selected point
is at most $\widetilde w+\epsilon_{\mathrm{ev}}$.
If $f$ is $K$-Lipschitz, the directional term
$\delta$ is again replaced by $K\delta$.

Ordinary floating-point evaluation alone does
not provide a certified value of
$\epsilon_{\mathrm{ev}}$.
For an infinite candidate family, the geometric
bound in Theorem~\ref{thm:width} remains valid,
but evaluating
$f(\vec n)=\sup_jh_j(\vec n)$ requires an
analytic expression or a separate evaluation
procedure with a certified error bound.
The directional grid discretizes only the
choice of axis.

\subsection{A rotated anisotropic Pauli example}
\label{sec:example}

To illustrate the effect of directional optimization,
consider the pair $\{\id,\cE_R\}$, where $\cE_R$
is a Pauli channel expressed in a rotated basis.
Choose the right-handed orthonormal frame
\begin{equation}
\begin{aligned}
\vec e_1&=\frac{(1,2,3)^{\mathsf T}}{\sqrt{14}},\\
\vec e_2&=\frac{(2,-1,0)^{\mathsf T}}{\sqrt5},
\qquad
\vec e_3=\vec e_1\times\vec e_2,
\end{aligned}
\label{eq:rotated-frame}
\end{equation}
and set $R=[\,\vec e_1\ \vec e_2\ \vec e_3\,]\in SO(3)$.
Let $\mathcal U$ be a qubit unitary conjugation
that induces $R$ on Bloch vectors, and define
\begin{equation}
\begin{aligned}
\cE_R&=\mathcal U\circ\mathcal P\circ\mathcal U^{-1},\\
\mathcal P(H)&=\sum_{k=0}^3p_k\sigma_kH\sigma_k,\\
(p_0,p_1,p_2,p_3)&=(0.55,0.25,0.15,0.05).
\end{aligned}
\label{eq:anisotropic-channel}
\end{equation}
The probabilities are nonnegative and sum to one,
so this construction defines a CPTP channel.
Its Bloch parameters are
\[
T_R=R\operatorname{diag}(0.6,0.4,0.2)R^{\mathsf T},
\qquad
\vec t_R=\vec0.
\]
Writing
\[
D=I_3-T_R
=R\operatorname{diag}(0.4,0.6,0.8)R^{\mathsf T},
\]
Eq.~\eqref{eq:blochwidth} gives
\begin{equation}
f(\vec n)=\frac12\|D\vec n\|_2,
\qquad
w=0.2,
\qquad
\vec n_*=\pm\vec e_1.
\label{eq:anisotropic-width}
\end{equation}
The width follows from the smallest singular
value of $D$, and its minimizing axis is
not aligned with a coordinate axis.
The analytic width also provides a check of the grid calculation.

\emph{Strict advantage of general isometries.}
Unlike the directional optimization, the unrestricted problem can exploit complementary anisotropic contractions. For any encoder, the centered local difference map has Pauli matrix $T_XD$. Since $DD^{\mathsf T}\succeq 0.4^2 I_3$,
\[
(T_XD)(T_XD)^{\mathsf T}
\succeq 0.4^2 T_XT_X^{\mathsf T}.
\]
Eigenvalue monotonicity implies $s_j(T_XD)\ge 0.4s_j(T_X)$ for each ordered singular value. Lemma~\ref{lem:norm} and Theorem~\ref{thm:sharp} therefore give
\[
\max_X\tfrac12\dn{\cN_X\circ(\id-\cE_R)}
\ge 0.4\kappa.
\]
For an explicit upper bound, align the canonical input axes with the columns of $R$ (precompose with $\mathcal U^{-1}$) and choose
\[
\beta=\frac\pi4,\qquad
\alpha=\frac\pi4-\arcsin\frac14.
\]
Writing $x=\sqrt{15}/4$ and $y=1/4$, both complementary Bloch matrices in the aligned frame are $\operatorname{diag}(x,y,xy)$. The local differences have singular values $0.4x,0.6y,0.8xy$. The first is largest and exceeds the sum of the other two, since $0.4x>0.15+0.2x$. By Lemma~\ref{lem:norm} both local leakages equal $0.2x$. Hence
\begin{equation}
0.4\kappa\le L_*^{2,2}\le\frac{\sqrt{15}}{20}<w=0.2.
\label{eq:rotated-analytic-gap}
\end{equation}
Numerically, this encloses the optimum between approximately $0.176641$ and $0.193649$. The explicit encoder improves on every axis-copying encoder by at least $3.17\%$ relative to the optimal axis leakage. No claim of global optimality of this encoder is needed.

For this example,
\[
|f(\vec n)-f(\vec n')|
\le\frac12\|D\|_{2\to2}\|\vec n-\vec n'\|_2
=0.4\|\vec n-\vec n'\|_2.
\]
The grid correction can therefore be tightened
from $\pi/m$ to $0.4\pi/m$.
This improves the directional discretization
bound while leaving the general approximation
factor $\sqrt2$ unchanged.

Table~\ref{tab:directional} reports the grid
results and certified intervals.
At $m=64$, a selected direction has polar
angle $13\pi/64$ and azimuthal angle $23\pi/64$,
giving
\[
\widehat{\vec n}
\simeq
(0.254694,0.538506,0.803208)^{\mathsf T}.
\]
It is close to the analytic minimizing direction
\[
\vec e_1
\simeq
(0.267261,0.534522,0.801784)^{\mathsf T}.
\]
The exact angles specify the encoder; the
rounded coordinates are given only for comparison.

For the fixed coordinate axis
$\vec e_z=(0,0,1)^{\mathsf T}$, the leakage is
\[
f(\vec e_z)
=
\frac12\sqrt{\frac{58}{175}}
\simeq0.287849.
\]
The selected grid encoder has certified leakage
below $0.200024$, corresponding to a reduction
of approximately $30.51\%$.

\begin{table*}[tb]
\caption{
Directional-grid results for the rotated Pauli pair.
The $\widehat w$ column gives floating-point estimates
of the grid minima. Certified interval endpoints
are rounded outward to six decimal places.
The intervals for $L_*^{2,2}$ use the grid certificate
and Theorem~\ref{thm:width}, without substituting
the known analytic width $w=0.2$.
}
\label{tab:directional}
\begin{ruledtabular}
\begin{tabular}{rrrrr}
$m$ & Directions & $\widehat w$
& Certified interval for $w$
& Certified interval for $L_*^{2,2}$\\
8 & 114 & 0.206343
& $[0.049263,0.206344]$
& $[0.034834,0.206344]$\\
16 & 482 & 0.201020
& $[0.122480,0.201021]$
& $[0.086606,0.201021]$\\
32 & 1986 & 0.200685
& $[0.161414,0.200685]$
& $[0.114137,0.200685]$\\
64 & 8066 & 0.200023
& $[0.180388,0.200024]$
& $[0.127553,0.200024]$
\end{tabular}
\end{ruledtabular}
\end{table*}

The accompanying script evaluates all grid points using 40-digit interval arithmetic.
If $[\ell_g,u_g]$ encloses the true value
$f(\vec n_g)$, then
\begin{equation}
\max\left\{0,\min_g\ell_g-\frac{0.4\pi}{m}\right\}
\le w\le\min_g u_g.
\label{eq:interval-width}
\end{equation}
The selected grid point's upper endpoint bounds its attained leakage. Combining this with the lower width bound and Theorem~\ref{thm:width} gives the reported leakage interval. All endpoints, including the discretization correction, are rounded outward.

The grid certifies the axis width without prior knowledge of the minimizing direction; Eq.~\eqref{eq:rotated-analytic-gap} separately certifies a strictly better general isometry. The exact unrestricted optimum remains open.
\subsection{Spherical preparation families and sharpness}
\label{sec:sharpness}

The factor $\sqrt2$ cannot be improved uniformly, even
over finite families. To prove this, it suffices to
consider preparation channels: qubit-input channels
that discard the input and prepare a prescribed state.

Fix $0<r\le1$ and define
\begin{equation}
\mathfrak R_r
=
\{\cR_{\rho_{\vec u}}:\vec u\in S^2\},
\qquad
\rho_{\vec u}=\rho(r\vec u).
\label{eq:spherical-family}
\end{equation}
The prepared states lie on the Bloch sphere of
radius $r$ and are pure when $r=1$.
Each channel has Bloch parameters
$T_{\vec u}=0$ and $\vec t_{\vec u}=r\vec u$.

\begin{theorem}[Sharpness of the axis approximation]
\label{thm:factor}
For two qubit shares,
\begin{equation}
w(\mathfrak R_r)=r,
\qquad
L_*^{2,2}(\mathfrak R_r)=\frac r{\sqrt2}.
\label{eq:spherical-optimum}
\end{equation}
Moreover, no constant smaller than $\sqrt2$
can replace the approximation factor in
Theorem~\ref{thm:width}, even when restricted
to finite candidate families.
\end{theorem}

\begin{proof}
For a pair of preparation directions,
Eq.~\eqref{eq:blochwidth} gives
\[
h_{\vec u,\vec v}(\vec n)
=
\frac r2
|\vec n^{\mathsf T}(\vec u-\vec v)|.
\]
For every unit axis $\vec n$, this quantity
is at most $r$, with equality at
$\vec u=\vec n$ and $\vec v=-\vec n$.
Thus $w(\mathfrak R_r)=r$.

Next fix an arbitrary encoding.
The local difference map for a pair
$\vec u,\vec v$ has the form
\[
H\longmapsto\Tr(H)K_X,
\qquad
K_X=\cN_X(\rho_{\vec u}-\rho_{\vec v}).
\]
For a joint probe state $\omega_{RQ}$,
the reference-extended output difference is
$\omega_R\otimes K_X$, whose trace norm is
$\|K_X\|_1$.
Since a channel difference attains its diamond
norm on a probe state, reference assistance
provides no gain for these preparation channels.

In Bloch coordinates,
\[
\frac12\|K_X\|_1
=
\frac r2\|T_X(\vec u-\vec v)\|_2.
\]
Choosing antipodal directions along a largest
right singular vector of $T_X$ gives
\begin{equation}
L(M;\mathfrak R_r)
=
r\max_{X\in\{A,B\}}\|T_X\|_{2\to2}.
\label{eq:spherical-fixed-encoder}
\end{equation}
Equation~\eqref{eq:singular-direction} bounds
this quantity below by $r/\sqrt2$.
The encoder $V_{0,\pi/4}$ has
$\|T_A\|_{2\to2}=\|T_B\|_{2\to2}=1/\sqrt2$,
so it attains the bound on both shares.
This proves Eq.~\eqref{eq:spherical-optimum}.

To establish sharpness for finite families,
let $m\ge4$ be even and consider the
longitude--latitude grid
\begin{equation}
\vec u_{jk}
=
\begin{pmatrix}
\sin(j\pi/m)\cos(k\pi/m)\\
\sin(j\pi/m)\sin(k\pi/m)\\
\cos(j\pi/m)
\end{pmatrix},
\label{eq:preparation-grid}
\end{equation}
where $0\le j\le m$ and $0\le k<2m$.
After duplicate poles are removed, the resulting
set $U_m$ contains
\[
N_m=2m(m-1)+2
\]
distinct directions. Define the finite family
\[
\mathfrak R_{r,m}
=
\{\cR_{\rho_{\vec u}}:\vec u\in U_m\}.
\]

As in Sec.~\ref{sec:grid}, every point on the
sphere can be connected to a grid point by
a meridian-and-parallel path of length at most
$\pi/m$. Hence the angular covering radius
is at most $\pi/m$.
The grid is also antipodally symmetric.
For any fixed $\vec n$, this symmetry implies
\[
\max_{\vec u,\vec v\in U_m}
\frac12|\vec n\cdot(\vec u-\vec v)|
=
\max_{\vec u\in U_m}|\vec n\cdot\vec u|.
\]
The covering property therefore gives
\begin{equation}
\begin{aligned}
w(\mathfrak R_{r,m})
&=
r\min_{\|\vec n\|_2=1}
\max_{\vec u\in U_m}|\vec n\cdot\vec u|\\
&\ge r\cos\frac{\pi}{m}.
\end{aligned}
\label{eq:finite-spherical-width}
\end{equation}

The encoder $V_{0,\pi/4}$ has leakage at most
$r/\sqrt2$ on this finite subfamily.
Equality holds for this encoder because
$U_m$ contains the antipodal $x$ directions,
which realize its largest local singular value.
Consequently,
\[
L_*^{2,2}(\mathfrak R_{r,m})\le\frac r{\sqrt2}.
\]
This bounds the optimum from above without establishing
optimality of $V_{0,\pi/4}$ for the finite family.

Combining this upper bound with
Eq.~\eqref{eq:finite-spherical-width} and
Theorem~\ref{thm:width} yields
\begin{equation}
\sqrt2\cos\frac{\pi}{m}
\le
\frac{w(\mathfrak R_{r,m})}
     {L_*^{2,2}(\mathfrak R_{r,m})}
\le\sqrt2.
\label{eq:sharp-factor-limit}
\end{equation}
The denominator is positive by the width lower bound. Taking even $m\to\infty$ proves sharpness for finite families.
\end{proof}

Table~\ref{tab:sharpgrid} lists the analytic
lower bounds in Eq.~\eqref{eq:sharp-factor-limit},
rounded downward to six decimal places.
They are independent of the radius $r>0$.
This example also shows that the gap between
axis-copying and general isometric encoders
can persist even when a reference provides
no discrimination advantage.

\begin{table}[tb]
\caption{
Finite preparation families approaching the
sharp approximation factor.
The last column gives
$\sqrt2\cos(\pi/m)$, a lower bound on
$w(\mathfrak R_{r,m})/
L_*^{2,2}(\mathfrak R_{r,m})$,
rounded downward to six decimal places.
}
\label{tab:sharpgrid}
\begin{ruledtabular}
\begin{tabular}{rrr}
$m$ & $N_m$ & Ratio lower bound\\
8  & 114  & 1.306562\\
16 & 482  & 1.387039\\
32 & 1986 & 1.407403\\
64 & 8066 & 1.412510
\end{tabular}
\end{ruledtabular}
\end{table}

\subsection{Stability and amplitude damping}
\label{sec:stability-ad}

The worst-case approximation factor does not describe
every family. After proving stability under channel
perturbations, we use the amplitude-damping difference
map to obtain a stronger guarantee.

\textit{Stability under channel perturbations.}
Let
$\mathfrak E=\{\cE_\lambda\}$ and
$\mathfrak F=\{\mathcal F_\lambda\}$
have the same label set and common input and
output spaces, with qubit outputs. Suppose that
\begin{equation}
\sup_\lambda
\frac12\dn{\cE_\lambda-\mathcal F_\lambda}
\le\varepsilon.
\label{eq:channel-perturbation}
\end{equation}
Then
\begin{equation}
\begin{aligned}
\left|
L_*^{2,2}(\mathfrak E)-L_*^{2,2}(\mathfrak F)
\right|
&\le2\varepsilon,\\
|w(\mathfrak E)-w(\mathfrak F)|
&\le2\varepsilon.
\end{aligned}
\label{eq:stability}
\end{equation}

\begin{proof}
Write $\Delta^{\mathfrak E}_{\lambda\nu}$
and $\Delta^{\mathfrak F}_{\lambda\nu}$
for the corresponding pairwise differences.
The triangle inequality gives
\begin{align}
\dn{
\Delta^{\mathfrak E}_{\lambda\nu}
-\Delta^{\mathfrak F}_{\lambda\nu}
}
&\le
\dn{\cE_\lambda-\mathcal F_\lambda}
+\dn{\cE_\nu-\mathcal F_\nu}
\nonumber\\
&\le4\varepsilon.
\end{align}
For any fixed encoder and share, contraction
under CPTP postprocessing and the reverse
triangle inequality imply
\[
\left|
\dn{\cN_X\circ\Delta^{\mathfrak E}_{\lambda\nu}}
-
\dn{\cN_X\circ\Delta^{\mathfrak F}_{\lambda\nu}}
\right|
\le4\varepsilon.
\]
Multiplying by $1/2$ and taking the supremum
over label pairs and the maximum over shares
therefore yields
\[
L(M;\mathfrak E)
\le L(M;\mathfrak F)+2\varepsilon.
\]
The error bound is independent of $M$, so
minimization over encoders preserves the
inequality. Exchanging the two families gives
the reverse bound and proves the first line
of Eq.~\eqref{eq:stability}.
Restricting the same argument to axis-copying
encoders and minimizing over the axis proves
the second line.
\end{proof}

\textit{Amplitude damping: a stronger lower bound.}
Amplitude damping describes relaxation from
$\ket1$ to $\ket0$ and acts differently on
the transverse and longitudinal Bloch components.
For $0\le\gamma\le1$, let $\mathcal A_\gamma$
have Kraus operators
\begin{equation}
A_0=
\begin{pmatrix}
1&0\\
0&\sqrt{1-\gamma}
\end{pmatrix},
\qquad
A_1=
\begin{pmatrix}
0&\sqrt\gamma\\
0&0
\end{pmatrix}.
\label{eq:amplitude-kraus}
\end{equation}
Its Bloch parameters are
\begin{equation}
\begin{aligned}
T_\gamma
&=\operatorname{diag}
\bigl(\sqrt{1-\gamma},\sqrt{1-\gamma},1-\gamma\bigr),\\
\vec t_\gamma&=(0,0,\gamma)^{\mathsf T}.
\end{aligned}
\label{eq:amplitude-bloch}
\end{equation}
Set
\[
a_\gamma=1-\sqrt{1-\gamma}.
\]
For the pair $\{\id,\mathcal A_\gamma\}$,
Eq.~\eqref{eq:blochwidth} gives
\begin{equation}
h(\vec n)
=
\frac12\left[
\sqrt{a_\gamma^2(1-n_z^2)+\gamma^2n_z^2}
+\gamma|n_z|
\right].
\label{eq:ADaxis}
\end{equation}
Since $a_\gamma\le\gamma$, the square-root
term is at least $a_\gamma$, and the remaining
term is nonnegative. Equality is attained
on the equator $n_z=0$, so
\begin{equation}
w(\{\id,\mathcal A_\gamma\})
=\frac{a_\gamma}{2}.
\label{eq:ADwidth}
\end{equation}
Thus any equatorial axis-copying encoder gives
the upper bound $L_*^{2,2}\le a_\gamma/2$.

A stronger lower bound than the general
width bound follows from a factorization
of the channel difference. For $\gamma>0$,
define
\[
t=\frac{a_\gamma}{\gamma}\in(0,1],
\]
and let $\mathcal D_t$ preserve diagonal
matrix entries and multiply off-diagonal
entries by $t$. Its inverse is
\begin{equation}
\mathcal D_t^{-1}
=
\frac{1+t^{-1}}2\,\id
+
\frac{1-t^{-1}}2\,\mathcal Z,
\qquad
\mathcal Z(H)=ZHZ.
\label{eq:inverse-dephasing}
\end{equation}
Although $\mathcal D_t$ is a channel, its
inverse is used here only as a linear map.
Define
\[
\Lambda=-\frac1\gamma\mathcal D_t^{-1}.
\]
We claim that
\begin{equation}
\id-\cR_{\proj0}
=
(\mathcal A_\gamma-\id)\circ\Lambda,
\qquad
\dn{\Lambda}=\frac1{a_\gamma}.
\label{eq:ADfactor}
\end{equation}

To verify the map identity, take an arbitrary
matrix $H=(h_{ij})_{i,j=0}^1$. Direct calculation gives
\[
(\mathcal A_\gamma-\id)(H)
=
\begin{pmatrix}
\gamma h_{11}&-a_\gamma h_{01}\\
-a_\gamma h_{10}&-\gamma h_{11}
\end{pmatrix}.
\]
The map $\Lambda$ multiplies diagonal entries
by $-1/\gamma$ and off-diagonal entries by
$-1/a_\gamma$. Substituting these rescaled
entries into the preceding expression yields
\[
\begin{pmatrix}
-h_{11}&h_{01}\\
h_{10}&h_{11}
\end{pmatrix}
=
H-\Tr(H)\proj0.
\]
Hence the factorization holds on the entire
operator space.

To compute the norm, note that the absolute
sum of the two coefficients in
Eq.~\eqref{eq:inverse-dephasing} is $1/t$.
The triangle inequality therefore gives
$\dn{\mathcal D_t^{-1}}\le1/t$.
A Bell input attains this bound because
$\id$ and $\mathcal Z$ map it to orthogonal
Bell states. Consequently,
\[
\dn{\Lambda}
=
\frac1\gamma\dn{\mathcal D_t^{-1}}
=
\frac1{\gamma t}
=
\frac1{a_\gamma},
\]
as asserted.

Now compose Eq.~\eqref{eq:ADfactor} with
the local channel of an arbitrary encoding.
Since
$\cN_X\circ\cR_{\proj0}
=\cR_{\cN_X(\proj0)}$,
submultiplicativity gives
\begin{equation}
\begin{aligned}
\frac12\dn{\cN_X-\cR_{\cN_X(\proj0)}}
&\le
\frac12
\dn{\cN_X\circ(\mathcal A_\gamma-\id)}
\dn{\Lambda}.
\end{aligned}
\label{eq:AD-local-bound}
\end{equation}
Theorem~\ref{thm:sharp} ensures that the
left-hand side is at least $\kappa$
for one of the two shares.
Using $\dn{\Lambda}=1/a_\gamma$ therefore
gives, for every encoder,
\[
L(M;\{\id,\mathcal A_\gamma\})
\ge\kappa a_\gamma.
\]
Minimizing over encoders and combining this
bound with Eq.~\eqref{eq:ADwidth}, we obtain
\begin{equation}
\kappa a_\gamma
\le
L_*^{2,2}(\{\id,\mathcal A_\gamma\})
\le
\frac{a_\gamma}{2}.
\label{eq:AD}
\end{equation}
For $\gamma=0$, the candidate channels coincide
and all three quantities vanish, so the bound
also holds at that endpoint.

For $\gamma>0$, an equatorial axis-copying
encoder consequently satisfies
\begin{equation}
\frac{
L(M_{\vec n};\{\id,\mathcal A_\gamma\})
}{
L_*^{2,2}(\{\id,\mathcal A_\gamma\})
}
\le
\frac1{2\kappa}
\simeq1.13224,
\qquad n_z=0.
\label{eq:AD-ratio}
\end{equation}
This is stronger than the general factor-$\sqrt2$
guarantee. Equation~\eqref{eq:AD} bounds the leakage,
but does not determine its exact optimum.

\section{Conclusions and outlook}\label{sec:discussion}
We have quantified how well a fixed bipartite isometry can hide a channel label from local observers while preserving the channel output globally. For qubit outputs and arbitrary finite-dimensional inputs, exact masking is equivalent to the Hermitian difference space having dimension at most two. The criterion gives a direct channel formulation of the known qubit-state geometry and an explicit axis-copying encoder.

For two qubit shares, the central benchmark is the sharp simultaneous-decoupling constant
\[
\kappa=
\frac{\sqrt{2\sqrt2-1}+\sqrt2-1}{4}.
\]
An explicit symmetric isometry attains this value on both complementary channels. The constant determines the exact optimal leakage for depolarizing families. Comparing reference-assisted and unassisted discrimination also shows that the availability of a reference can change the optimal encoder, even though an unassisted probe attains the leakage at the assisted optimum.

For general families, the best axis-copying encoder has leakage at most $\sqrt2$ times the unrestricted two-qubit optimum. Finite preparation families approach this ratio, so no smaller uniform factor is possible. Directional grids provide additive certificates for the axis optimization, and the amplitude-damping difference map gives a stronger family-specific guarantee. These certificates do not, in general, determine the optimum over all isometries.

The resource restrictions are essential. A qutrit erasure construction improves on the two-qubit depolarizing value, and randomized recoverable encodings need not obey the same lower bounds. The leakage considered here also pertains specifically to single-use pairwise discrimination. Open problems include the exact two-qutrit optimum, the amplitude-damping optimum, higher-dimensional exact masking criteria, and conditions under which axis copying is globally optimal.

\begin{acknowledgments}
This work was supported by the National Natural Science Foundation of China (Grant No.~12301590) and the Science Research Project of the Hebei Education Department (Grant No.~BJ2025061). The authors used OpenAI’s ChatGPT-6.1 Sol to assist with exploratory literature searches, checks of mathematical derivations, and
language editing. All AI-assisted content and calculations were independently checked by the authors.
\end{acknowledgments}

\appendix
\section{Fair postselection and a circuit realization}
\label{app:postselection}

A fair single-Kraus acceptance branch cannot improve
the depolarizing benchmark. We prove this statement
and then give a unitary implementation of the canonical
isometry.

\subsection{Fair postselection with a single Kraus operator}

Consider an accepted encoding branch described
by a single Kraus operator
$K:Q'\to A\otimes B$, with $K^\dagger K\le I_{Q'}$.
For fixed share dimensions and a prescribed
acceptance probability $p\in(0,1]$, define
\begin{equation}
\begin{aligned}
L_{*,p}^{\mathrm{single}}(\mathfrak E)
=
\inf\bigl\{
L(M;\mathfrak E):\;&K^\dagger K=pI_{Q'},\\
&M=K/\sqrt p
\bigr\}.
\end{aligned}
\label{eq:postselection-optimum}
\end{equation}
The constraint is imposed on the entire encoding
input space. It ensures that the accepted branch
has probability $p$ for every input state and
that its normalized action is isometric:
\[
M^\dagger M=I_{Q'},
\qquad
\frac{K Y K^\dagger}{p}=MYM^\dagger.
\]
The normalized branch therefore belongs to the
isometric encoding model of the main text.
For this globally constrained class,
$K=\sqrt p\,M$ establishes a correspondence
with all admissible isometries, so fixing $p$
does not change the optimal normalized leakage.

Fairness on the candidate outputs implies this global
constraint when those outputs span the operator space.
Suppose that
\begin{equation}
\Tr[K\cE_\lambda(\rho)K^\dagger]=p
\qquad
\text{for every }\lambda
\text{ and }\rho\in\mathcal D(Q),
\label{eq:fairness}
\end{equation}
and assume that the candidate output states
span the full output operator space:
\begin{equation}
\operatorname{span}_{\CC}
\{\cE_\lambda(\rho):
\lambda,\ \rho\in\mathcal D(Q)\}
=
\mathcal L(Q').
\label{eq:output-spanning}
\end{equation}
Since each candidate output has unit trace,
Eq.~\eqref{eq:fairness} gives
\[
\Tr[(K^\dagger K-pI_{Q'})\cE_\lambda(\rho)]=0.
\]
By the spanning assumption and linearity,
\[
\Tr[(K^\dagger K-pI_{Q'})Y]=0
\qquad
\text{for every }Y\in\mathcal L(Q').
\]
Nondegeneracy of the trace pairing then implies
$K^\dagger K=pI_{Q'}$.
Consequently, every fair accepted branch
satisfying these assumptions has the form
$K=\sqrt p\,M$ with $M$ an isometry.

The spanning condition holds whenever the
identity channel is among the candidates:
its outputs include every input density
operator, and density operators span the full
matrix algebra over $\CC$.
In particular, for the pair
$\{\id,\mathcal P_s\}$ with two qubit shares,
every fair single-Kraus branch has normalized
leakage at least $\kappa s$.
Conversely, $K=\sqrt p\,V_*$ attains this value
with acceptance probability $p$.
Therefore
\begin{equation}
L_{*,p}^{\mathrm{single}}
(\{\id,\mathcal P_s\})
=
\kappa s,
\qquad
0<p\le1.
\label{eq:postselection-depolarizing}
\end{equation}
Because the normalized branch is an equality
of linear maps, this conclusion also applies
to reference-assisted probes.

The spanning condition allows fairness on candidate
outputs to imply
$K^\dagger K=pI_{Q'}$ on the entire encoding
input space.
The single-Kraus assumption is also essential.
Combining several accepted Kraus operators
can produce a normalized channel that is not
isometric, so Eq.~\eqref{eq:postselection-depolarizing}
does not extend by this argument to general
probabilistic encoders.

\subsection{Unitary implementation of the canonical isometry}

Niu and Griffiths gave quantum circuits for the canonical copying machine \cite{niu1999}. In our conventions, Eq.~\eqref{eq:normalform} admits the following deterministic implementation using one ancilla qubit.
Place the encoding input in $A$, initialize
$B$ in $\ket0$, and use the rotation convention
\[
R_y(\theta)=\exp(-i\theta\sigma_2/2).
\]
Let $U_{\mathrm{CX}}$ denote a CNOT with
control $A$ and target $B$. Define
\begin{equation}
\begin{aligned}
U&=U_{\mathrm{CX}}\,W\,U_{\mathrm{CX}},\\
W&=
R_y(2\alpha)_A\otimes\proj0_B\\
&\quad+
R_y(2\beta-\pi)_A\otimes\proj1_B.
\end{aligned}
\label{eq:canonical-circuit}
\end{equation}
Here $W$ applies a rotation to $A$ conditioned
on the computational-basis value of $B$.
Its two control sectors are orthogonal, and
each rotation is unitary, so $W$ and $U$
are unitary.

For $\ket{00}$, the first CNOT is trivial and $W$ rotates the first qubit. The last CNOT gives
\[
U\ket{00}
=
\cos\alpha\ket{00}+\sin\alpha\ket{11}.
\]
For $\ket{10}$, the first CNOT produces $\ket{11}$. Using
\[
R_y(2\beta-\pi)\ket1
=
\cos\beta\ket0+\sin\beta\ket1,
\]
and applying the last CNOT gives
\[
U\ket{10}
=
\cos\beta\ket{01}+\sin\beta\ket{10}.
\]
These outputs are the columns of $V_{\alpha\beta}$, so
linearity gives
\begin{equation}
U(\ket\psi_A\otimes\ket0_B)
=
V_{\alpha\beta}\ket\psi
\label{eq:circuit-isometry}
\end{equation}
for every input qubit state $\ket\psi$.

For the optimal encoder $V_*$, the parameters are
\[
\alpha_*=\frac{\pi}{4}-\theta_*
\simeq17.03124846^\circ,
\qquad
\beta_*=\frac{\pi}{4}=45^\circ.
\]
A joint receiver can decode by applying
$U^\dagger$ and tracing out the restored
ancilla. Explicitly, the map
\begin{equation}
\mathcal D_U(Y)=\Tr_B(U^\dagger YU)
\label{eq:circuit-decoder}
\end{equation}
is CPTP and satisfies
\[
\mathcal D_U
\bigl(V_{\alpha\beta}HV_{\alpha\beta}^\dagger\bigr)
=H
\]
for every input operator $H$.
The encoding itself requires no measurement
or postselection, and both output qubits
are retained as the two shares, in accordance
with the resource assumptions of
Sec.~\ref{sec:model}.

\section{Finite-matrix certificates}
\label{app:certificate}

Theorem~\ref{thm:width} bounds the optimal leakage
in terms of the axis width, but evaluating that
width requires an optimization over the unit sphere.
The matrix $C$ in Eq.~\eqref{eq:C} instead gives explicit
bounds that require no directional optimization,
although they need not be sharp.

Throughout this appendix, the candidate channels
have qubit inputs and outputs, both shares are
qubits, and the family contains $N\ge2$ labels.
Let
\[
\begin{gathered}
m=\frac{N(N-1)}2,\\
C=[\,C_1\ \cdots\ C_m\,],\\
C_j=[\,\vec b_j\mid S_j\,],
\end{gathered}
\]
where $j$ indexes all unordered label pairs.
Write
\[
\mu=\sigma_{\min}(C)
\]
for the smallest of the three singular values
of $C$, including zeros.
If $\mu=0$, then $\operatorname{rank}C<3$,
and Theorem~\ref{thm:exact} gives
$w(\mathfrak E)=L_*^{2,2}(\mathfrak E)=0$.
We first treat the full-row-rank case $\mu>0$.

\subsection{A right-inverse certificate}
\label{app:right-inverse}

Since $CC^{\mathsf T}$ is invertible, define
\begin{equation}
D=C^{\mathsf T}(CC^{\mathsf T})^{-1}
\in\mathbb R^{4m\times3},
\qquad
CD=I_3.
\label{eq:certificate-right-inverse}
\end{equation}
Partition $D$ into $m$ consecutive row blocks
$D_j\in\mathbb R^{4\times3}$, corresponding
to the column blocks $C_j$.
Write the $k$th column of $D_j$ as
\[
\vec d_{jk}
=
\begin{pmatrix}
d_{jk,0}\\
\vec g_{jk}
\end{pmatrix},
\qquad
d_{jk,0}\in\mathbb R,
\quad
\vec g_{jk}\in\mathbb R^3.
\]
Associate with each column the Hermitian operator
\begin{equation}
H_{jk}
=
\frac12\left(
d_{jk,0}I_2+\vec g_{jk}\cdot\vec{\sigma}
\right),
\label{eq:certificate-operators}
\end{equation}
and define
\begin{equation}
\begin{aligned}
\Lambda_j(Y)
&=
\sum_{k=1}^3\Tr(\sigma_kY)H_{jk},\\
B
&=
\sum_{j=1}^m\sum_{k=1}^3
\max\{|d_{jk,0}|,\|\vec g_{jk}\|_2\}.
\end{aligned}
\label{eq:budget}
\end{equation}
The maps $\Lambda_j$ are auxiliary linear maps;
they are not required to be completely positive
or trace preserving.

The right inverse reconstructs $P_0$ from the candidate
differences. To see this, note that
\[
CD=\sum_{j=1}^mC_jD_j=I_3
\]
implies, column by column,
\[
\sum_{j=1}^mC_j\vec d_{jk}=\vec e_k,
\]
where $\vec e_k$ is the $k$th standard basis
vector of $\mathbb R^3$.
Since $\vec d_{jk}$ is the Pauli-coordinate
vector of $H_{jk}$, Eq.~\eqref{eq:affine} gives
\[
\sum_{j=1}^m\Delta_j(H_{jk})=\frac{\sigma_k}{2}.
\]
Multiplying by $\Tr(\sigma_kY)$ and summing
over $k$ yields
\begin{align*}
\sum_{j=1}^m\Delta_j(\Lambda_j(Y))
&=
\frac12\sum_{k=1}^3
\Tr(\sigma_kY)\sigma_k\\
&=
Y-\frac{\Tr Y}{2}I_2
=P_0(Y).
\end{align*}
Thus the identity
\begin{equation}
\sum_{j=1}^m\Delta_j\circ\Lambda_j=P_0
\label{eq:certificate-factor}
\end{equation}
holds on the entire operator space.

For any encoding $M$ and either share $X$,
Eq.~\eqref{eq:certificate-factor}, the triangle
inequality, and submultiplicativity of the
diamond norm imply
\begin{align}
\frac12\dn{\cN_X\circ P_0}
&\le
\frac12\sum_{j=1}^m
\dn{\cN_X\circ\Delta_j\circ\Lambda_j}
\nonumber\\
&\le
\frac12\sum_{j=1}^m
\dn{\cN_X\circ\Delta_j}\,
\dn{\Lambda_j}
\nonumber\\
&\le
L(M;\mathfrak E)
\sum_{j=1}^m\dn{\Lambda_j}.
\label{eq:certificate-norm-chain}
\end{align}
Taking the maximum over the two shares and
using Theorem~\ref{thm:sharp} at the centers
$\sigma_X=\cN_X(I_2/2)$ gives
\[
\kappa
\le
L(M;\mathfrak E)\sum_{j=1}^m\dn{\Lambda_j}.
\]
The sum on the right is nonzero because
Eq.~\eqref{eq:certificate-factor} reconstructs
the nonzero map $P_0$. Hence
\begin{equation}
L(M;\mathfrak E)
\ge
\frac{\kappa}
{\sum_{j=1}^m\dn{\Lambda_j}}.
\label{eq:certificate-map-bound}
\end{equation}

A computable bound on the denominator follows from the
eigenvalues of $H_{jk}$:
\[
\frac12\left(
d_{jk,0}\pm\|\vec g_{jk}\|_2
\right).
\]
Their absolute values sum to
\begin{equation}
\tn{H_{jk}}
=
\max\{|d_{jk,0}|,\|\vec g_{jk}\|_2\}.
\label{eq:certificate-trace-norm}
\end{equation}
For the rank-one linear map
\[
\Phi_{jk}(Y)=\Tr(\sigma_kY)H_{jk},
\]
the reference-extended output on an arbitrary
operator $S$ is
\[
(\id_R\otimes\Phi_{jk})(S)
=
\Tr_Q[(I_R\otimes\sigma_k)S]\otimes H_{jk}.
\]
Trace-norm duality gives
\[
\left\|
\Tr_Q[(I_R\otimes\sigma_k)S]
\right\|_1
\le
\|\sigma_k\|_\infty\|S\|_1
=\|S\|_1.
\]
Consequently,
$\dn{\Phi_{jk}}\le\tn{H_{jk}}$.
Since $\Lambda_j=\sum_k\Phi_{jk}$,
\[
\dn{\Lambda_j}
\le\sum_{k=1}^3\tn{H_{jk}},
\qquad
\sum_{j=1}^m\dn{\Lambda_j}\le B.
\]
Substituting this estimate into
Eq.~\eqref{eq:certificate-map-bound} and
minimizing over encoders establishes
\begin{equation}
L_*^{2,2}(\mathfrak E)\ge\frac{\kappa}{B}.
\label{eq:budget-bound}
\end{equation}

\subsection{Bounds from the smallest singular value}
\label{app:singular-bounds}

A second certificate follows directly from
$\mu$, without constructing the auxiliary maps.
For any unit axis $\vec n$,
Eq.~\eqref{eq:blochwidth} gives
\begin{align}
2h_j(\vec n)
&=
|\vec n^{\mathsf T}\vec b_j|
+\|S_j^{\mathsf T}\vec n\|_2
\nonumber\\
&\ge
\sqrt{
|\vec n^{\mathsf T}\vec b_j|^2
+\|S_j^{\mathsf T}\vec n\|_2^2
}
\nonumber\\
&=
\|C_j^{\mathsf T}\vec n\|_2.
\label{eq:block-width-lower}
\end{align}
The block structure of $C$ further implies
\begin{align}
m\max_j\|C_j^{\mathsf T}\vec n\|_2^2
&\ge
\sum_{j=1}^m\|C_j^{\mathsf T}\vec n\|_2^2
\nonumber\\
&=
\|C^{\mathsf T}\vec n\|_2^2
\nonumber\\
&=
\vec n^{\mathsf T}CC^{\mathsf T}\vec n
\ge\mu^2.
\label{eq:block-singular-bound}
\end{align}
Therefore every unit direction satisfies
\[
\max_jh_j(\vec n)\ge\frac{\mu}{2\sqrt m}.
\]
Minimizing over axes and applying
Theorem~\ref{thm:width} yields
\begin{equation}
L_*^{2,2}(\mathfrak E)
\ge
\frac{w(\mathfrak E)}{\sqrt2}
\ge
\frac{\mu}{2\sqrt{2m}}.
\label{eq:spectral-lower}
\end{equation}

For an upper bound, choose a unit left singular
vector $\vec n_\mu$ of $C$ corresponding to
$\mu$, so that
\[
\|C^{\mathsf T}\vec n_\mu\|_2=\mu.
\]
By Cauchy--Schwarz,
\begin{align}
h_j(\vec n_\mu)
&=
\frac12\left(
|\vec n_\mu^{\mathsf T}\vec b_j|
+\|S_j^{\mathsf T}\vec n_\mu\|_2
\right)
\nonumber\\
&\le
\frac1{\sqrt2}
\|C_j^{\mathsf T}\vec n_\mu\|_2.
\label{eq:block-width-upper}
\end{align}
Hence
\begin{align}
w(\mathfrak E)
&\le\max_jh_j(\vec n_\mu)
\nonumber\\
&\le
\frac1{\sqrt2}
\max_j\|C_j^{\mathsf T}\vec n_\mu\|_2
\nonumber\\
&\le
\frac1{\sqrt2}
\|C^{\mathsf T}\vec n_\mu\|_2
=\frac{\mu}{\sqrt2}.
\label{eq:spectral-upper}
\end{align}
This bound is constructive: the axis-copying
encoder $M_{\vec n_\mu}$ has leakage at most
$\mu/\sqrt2$.

Combining Eqs.~\eqref{eq:spectral-lower}
and \eqref{eq:spectral-upper} gives
\begin{equation}
\frac{\mu}{2\sqrt{2m}}
\le
L_*^{2,2}(\mathfrak E)
\le
w(\mathfrak E)
\le
\frac{\mu}{\sqrt2}.
\label{eq:spectral-certificate}
\end{equation}
These inequalities also hold when $\mu=0$:
a unit vector in $\ker C^{\mathsf T}$ gives
an exact axis-copying encoder, so both
$w(\mathfrak E)$ and $L_*^{2,2}(\mathfrak E)$
vanish.

For $\mu>0$, if the right-inverse quantity $B$
has also been computed, the two lower bounds
can be combined as
\begin{equation}
L_*^{2,2}(\mathfrak E)
\ge
\max\left\{
\frac{\kappa}{B},
\frac{\mu}{2\sqrt{2m}}
\right\}.
\label{eq:combined-certificate}
\end{equation}
The construction of $B$ requires $\mu>0$,
whereas Eq.~\eqref{eq:spectral-certificate}
applies in both rank-deficient and full-row-rank
cases.

Finally, these matrix certificates depend on
the representation of the candidate family.
Adding a duplicate candidate label can change
$C$, $\mu$, and $m$, while leaving the axis
width and the optimal leakage unchanged.
The bounds are therefore certificates for the specified
list of candidates; their spectral parameters are not
invariant under changes to that list.

\section{Range factorization and higher-dimensional bounds}
\label{app:higher}

We give a range criterion for factoring a centered map
through a channel difference and a decoupling bound from
complementary purities. We also show why the qubit
difference-space criterion does not extend directly to
higher output dimensions.

The dimension $d$ has different roles in the first
two subsections. In the range criterion, it is the
common input and output dimension of the candidate
channels. In the purity bound, it is the input
dimension of the encoding isometry.

\subsection{A range criterion}
\label{app:range}

Let
\[
\mathcal M_d^0
=
\{Y\in\mathcal M_d:\Tr Y=0\}
\]
denote the complex vector space of traceless
$d\times d$ matrices, of dimension $d^2-1$.

\begin{proposition}[Range criterion]
\label{prop:range}
Let
$\Delta=\cE-\mathcal F:\mathcal M_d\to\mathcal M_d$
be the difference of two CPTP maps.
There exist a state $\sigma\in\mathcal D(\CC^d)$
and a complex-linear map
$\Lambda:\mathcal M_d\to\mathcal M_d$ such that
\begin{equation}
\id-\cR_\sigma=\Delta\circ\Lambda
\label{eq:range-factorization}
\end{equation}
if and only if
\begin{equation}
\begin{aligned}
\operatorname{ran}\Delta=\mathcal M_d^0
&\quad\Longleftrightarrow\quad
\operatorname{rank}\Delta=d^2-1\\
&\quad\Longleftrightarrow\quad
\ker\Delta^\dagger=\CC I_d.
\end{aligned}
\label{eq:range-criterion}
\end{equation}
When these conditions hold, the factorization
exists for every state $\sigma$.
\end{proposition}

\begin{proof}
Since $\Delta$ is the difference of two
trace-preserving maps,
\[
\operatorname{ran}\Delta\subseteq\mathcal M_d^0.
\]
For any state $\sigma$, the map
$\id-\cR_\sigma$ has range exactly
$\mathcal M_d^0$: its output is traceless,
and it acts as the identity on every traceless
input. If Eq.~\eqref{eq:range-factorization}
holds, then
\begin{align*}
\mathcal M_d^0
&=\operatorname{ran}(\id-\cR_\sigma)\\
&=\operatorname{ran}(\Delta\circ\Lambda)\\
&\subseteq\operatorname{ran}\Delta
\subseteq\mathcal M_d^0.
\end{align*}
Hence $\operatorname{ran}\Delta=\mathcal M_d^0$.

Conversely, suppose that
$\operatorname{ran}\Delta=\mathcal M_d^0$.
Choose a linear right inverse
$\mathcal S:\mathcal M_d^0\to\mathcal M_d$,
so that $\Delta\circ\mathcal S$ is the identity
on $\mathcal M_d^0$.
For any state $\sigma$, define
\[
\Lambda=\mathcal S\circ(\id-\cR_\sigma).
\]
Because $\id-\cR_\sigma$ takes values in
$\mathcal M_d^0$, this gives
\[
\Delta\circ\Lambda=\id-\cR_\sigma.
\]
Thus the same right inverse supplies a
factorization for every choice of $\sigma$.

Finally, trace annihilation and
$\dim_{\CC}\mathcal M_d^0=d^2-1$ make the
range condition equivalent to the rank
condition. Hilbert--Schmidt orthogonality gives
\[
\ker\Delta^\dagger
=
(\operatorname{ran}\Delta)^\perp,
\qquad
(\mathcal M_d^0)^\perp=\CC I_d,
\]
which proves the remaining equivalence.
\end{proof}

The auxiliary map $\Lambda$ need not be a
quantum channel. Its role is to relate a
channel-difference norm to a distance from a
replacer channel, as in the amplitude-damping
factorization in Eq.~\eqref{eq:ADfactor}.

When $\mathcal F=\id$, the rank condition
in Eq.~\eqref{eq:range-criterion} is equivalent
to the fixed-operator space of $\cE$ being
one dimensional. It is also equivalent to
the existence of a unique stationary state.
Neither full rank of that state nor
aperiodicity is required.

For the less immediate implication, suppose that
$\omega$ is the unique stationary state and
consider the Ces\`aro averages
\[
\Gamma_n=\frac1n\sum_{k=0}^{n-1}\cE^k.
\]
For every density operator $\rho$,
\[
\cE(\Gamma_n(\rho))-\Gamma_n(\rho)
=
\frac{\cE^n(\rho)-\rho}{n},
\]
whose trace norm tends to zero.
The state space is compact, so every
subsequential limit of $\Gamma_n(\rho)$
is stationary and must therefore equal
$\omega$. It follows that
$\Gamma_n(\rho)\to\omega$ for every state.
Since density operators span $\mathcal M_d$
over $\CC$, linearity then gives
\[
\Gamma_n(Y)\longrightarrow\Tr(Y)\omega
\qquad
\text{for every }Y\in\mathcal M_d.
\]
Any fixed operator satisfies $\Gamma_n(Y)=Y$
and is consequently proportional to $\omega$.
Conversely, a one-dimensional fixed-operator
space contains only one trace-one stationary
state.

\subsection{A purity bound for arbitrary share dimensions}
\label{app:purity}

We now let $d$ denote the input dimension of
an isometry
\[
M:\CC^d\to A\otimes B,
\]
with finite share dimensions $d_A$ and $d_B$.
Consider its normalized pure Choi state
$\rho_{RAB}$ from Eq.~\eqref{eq:choi}, and write
\[
\rho_{RX}=\Tr_{\bar X}\rho_{RAB},
\qquad
\rho_X=\Tr_R\rho_{RX}.
\]
For arbitrary local states $\sigma_X$, define
\begin{equation}
F_X
=
\rho_{RX}-\frac{I_R}{d}\otimes\sigma_X.
\label{eq:purity-difference}
\end{equation}
Each $F_X$ is Hermitian and traceless.
It is also the output obtained by applying
$\id_R\otimes(\cN_X-\cR_{\sigma_X})$
to $\proj{\Omega_d}$.

Expanding the squared Hilbert--Schmidt norm gives
\begin{equation}
\begin{aligned}
\|F_X\|_2^2
&=
\Tr\left[
\left(
\rho_{RX}-\frac{I_R}{d}\otimes\sigma_X
\right)^2
\right]\\
&=
\Tr(\rho_{RX}^2)
-\frac2d\Tr(\rho_X\sigma_X)
+\frac1d\Tr(\sigma_X^2).
\end{aligned}
\label{eq:purity-expansion}
\end{equation}
Since $\rho_{RAB}$ is pure, complementary
reduced states have equal purities:
\begin{equation}
\Tr(\rho_{RA}^2)=\Tr(\rho_B^2),
\qquad
\Tr(\rho_{RB}^2)=\Tr(\rho_A^2).
\label{eq:complementary-purities}
\end{equation}
Adding Eq.~\eqref{eq:purity-expansion} for
the two shares and completing the squares
therefore yields
\begin{equation}
\begin{aligned}
\|F_A\|_2^2+\|F_B\|_2^2
={}&
\left(1-\frac1d\right)
\left[\Tr(\rho_A^2)+\Tr(\rho_B^2)\right]\\
&+\frac1d
\left(
\|\sigma_A-\rho_A\|_2^2
+\|\sigma_B-\rho_B\|_2^2
\right).
\end{aligned}
\label{eq:purity-identity}
\end{equation}
The second term is nonnegative.
Using $\Tr(\rho_X^2)\ge1/d_X$, we obtain
\begin{equation}
\|F_A\|_2^2+\|F_B\|_2^2
\ge
\left(1-\frac1d\right)
\left(\frac1{d_A}+\frac1{d_B}\right).
\label{eq:purity-sum-bound}
\end{equation}

To convert this estimate into a trace-norm
bound, let $F=F_+-F_-$ be the positive and
negative decomposition of a traceless
Hermitian operator. The positive operators
$F_+$ and $F_-$ have orthogonal supports and
equal traces, say
$\Tr F_+=\Tr F_-=t$. Hence
\[
\|F\|_2^2
=
\Tr(F_+^2)+\Tr(F_-^2)
\le2t^2
=
\frac12\|F\|_1^2.
\]
Thus $\|F\|_1\ge\sqrt2\,\|F\|_2$.

Using the normalized Choi probe and applying
this inequality to both shares gives
\begin{align}
\max_X\frac12\dn{\cN_X-\cR_{\sigma_X}}
&\ge
\frac12\max_X\|F_X\|_1
\nonumber\\
&\ge
\frac12
\sqrt{\frac{\|F_A\|_1^2+\|F_B\|_1^2}{2}}
\nonumber\\
&\ge
\frac12\sqrt{\|F_A\|_2^2+\|F_B\|_2^2}
\nonumber\\
&\ge c(d;d_A,d_B),
\label{eq:purity-decoupling}
\end{align}
where
\[
c(d;d_A,d_B)
=
\frac12
\sqrt{
\left(1-\frac1d\right)
\left(\frac1{d_A}+\frac1{d_B}\right)
}
\]
is the coefficient defined in
Eq.~\eqref{eq:purity-constant}.
The second step uses
$\max(a,b)\ge\sqrt{(a^2+b^2)/2}$, and the
last step follows from
Eq.~\eqref{eq:purity-sum-bound}.
The resulting bound holds for arbitrary
local centers and finite share dimensions.

In particular, set $d=2$ and choose
$\sigma_X=\cN_X(I_2/2)$.
Linearity gives
\[
\cR_{\sigma_X}=\cN_X\circ\cR_{I_2/2},
\qquad
\cN_X-\cR_{\sigma_X}=\cN_X\circ P_0.
\]
Equation~\eqref{eq:purity-decoupling} then implies
\[
\max_X\frac12\dn{\cN_X\circ P_0}
\ge c(2;d_A,d_B).
\]
Minimizing over isometries establishes
\begin{equation}
\kappa_{d_A,d_B}\ge c(2;d_A,d_B),
\label{eq:dimension-purity-bound}
\end{equation}
as used in Sec.~\ref{sec:dimensions}.
This argument evaluates the distance at the specified
centers; it does not assume their optimality for
outputs of dimension greater than two.

\subsection{Limits of the qubit criterion}
\label{app:higher-exact}

For qubit outputs, Theorem~\ref{thm:exact}
identifies exact maskability with the
difference space being a proper subspace
of $\mathsf H_0(2)$. The corresponding
proper-subspace condition is insufficient
in higher dimensions.

To see this, consider the four qubit states
\[
\proj0,\qquad
\proj1,\qquad
\proj+,\qquad
\proj{+i},
\]
where
\[
\ket+=\frac{\ket0+\ket1}{\sqrt2},
\qquad
\ket{+i}=\frac{\ket0+i\ket1}{\sqrt2}.
\]
Embed them into $\CC^3$ using an isometry
$P:\CC^2\to\CC^3$ and consider the preparation
channels with outputs $P\rho_\mu P^\dagger$.
The pairwise differences of the logical
qubit states span $\mathsf H_0(2)$.
Consequently, the embedded difference space is
\[
P\mathsf H_0(2)P^\dagger,
\]
a three-dimensional proper subspace of the
eight-dimensional space $\mathsf H_0(3)$.

Suppose that an isometry $M$ exactly masked
these preparation channels.
The composite isometry $MP$ would induce
logical-qubit local channels
\[
\widetilde{\cN}_X(H)=\cN_X(PHP^\dagger).
\]
Both local channels would have to annihilate
every difference $\rho_\mu-\rho_\nu$ and
therefore all of $\mathsf H_0(2)$.
This contradicts Theorem~\ref{thm:exact}.
The same construction can be embedded into
any output dimension $d\ge3$.
Thus a proper difference subspace alone
does not guarantee exact masking in higher
dimensions; its structure also matters.

Basis copying still gives a sufficient condition in
any finite output dimension. Suppose there is an
orthonormal basis $\{\ket{f_k}\}_{k=0}^{d-1}$
of $Q'$ such that
\begin{equation}
\Delta_{\lambda\nu}^\dagger(\proj{f_k})=0
\qquad
\text{for every }k,\lambda,\nu.
\label{eq:higher-basis-condition}
\end{equation}
The basis-copying isometry
\begin{equation}
M=\sum_{k=0}^{d-1}\ket{kk}\bra{f_k}
\label{eq:higher-basis-copying}
\end{equation}
then has identical local channels
\[
\cN_X(Y)
=
\sum_{k=0}^{d-1}
\bra{f_k}Y\ket{f_k}\proj{k},
\qquad X\in\{A,B\}.
\]
For any input operator $H$,
\begin{align*}
(\cN_X\circ\Delta_{\lambda\nu})(H)
&=
\sum_{k=0}^{d-1}
\Tr[\proj{f_k}\Delta_{\lambda\nu}(H)]
\proj{k}\\
&=
\sum_{k=0}^{d-1}
\Tr[
\Delta_{\lambda\nu}^\dagger(\proj{f_k})H
]
\proj{k}
=0.
\end{align*}
Hence Eq.~\eqref{eq:higher-basis-condition}
ensures exact masking, including in the
presence of an input reference.

Conversely, for the specified basis-copying
encoder, exact masking requires every
coefficient of the linearly independent
diagonal projectors $\proj{k}$ to vanish
for all inputs. By Hilbert--Schmidt duality,
this implies
Eq.~\eqref{eq:higher-basis-condition}.
The condition is therefore necessary and
sufficient within this fixed basis-copying
construction; no necessity claim is made
for general higher-dimensional isometric
encoders.



\begin{thebibliography}{40}
\bibitem{modi2018}
K. Modi, A. K. Pati, A. Sen(De), and U. Sen,
Masking quantum information is impossible,
Phys. Rev. Lett. \textbf{120}, 230501 (2018).
\bibitem{wootters1982}
W. K. Wootters and W. H. Zurek,
A single quantum cannot be cloned,
Nature \textbf{299}, 802 (1982).
\bibitem{dieks1982}
D. Dieks,
Communication by EPR devices,
Phys. Lett. A \textbf{92}, 271 (1982).
\bibitem{barnum1996}
H. Barnum, C. M. Caves, C. A. Fuchs, R. Jozsa, and B. Schumacher,
Noncommuting mixed states cannot be broadcast,
Phys. Rev. Lett. \textbf{76}, 2818 (1996).
\bibitem{pati2000}
A. K. Pati and S. L. Braunstein,
Impossibility of deleting an unknown quantum state,
Nature \textbf{404}, 164 (2000).
\bibitem{braunstein2007}
S. L. Braunstein and A. K. Pati,
Quantum information cannot be completely hidden in correlations:
Implications for the black-hole information paradox,
Phys. Rev. Lett. \textbf{98}, 080502 (2007).
\bibitem{liang2019}
X.-B. Liang, B. Li, and S.-M. Fei,
Complete characterization of qubit masking,
Phys. Rev. A \textbf{100}, 030304(R) (2019).
\bibitem{zhu2021}
H. Zhu,
Hiding and masking quantum information in complex and real
quantum mechanics,
Phys. Rev. Research \textbf{3}, 033176 (2021).
\bibitem{liang2020}
X.-B. Liang, B. Li, S.-M. Fei, and H. Fan,
Impossibility of masking a set of quantum states of nonzero measure,
Phys. Rev. A \textbf{101}, 042321 (2020).
\bibitem{ding2020}
F. Ding and X. Hu,
Masking quantum information on hyperdisks,
Phys. Rev. A \textbf{102}, 042404 (2020).
\bibitem{li2018}
M.-S. Li and Y.-L. Wang,
Masking quantum information in multipartite scenario,
Phys. Rev. A \textbf{98}, 062306 (2018).
\bibitem{shi2021}
F. Shi, M.-S. Li, L. Chen, and X. Zhang,
$k$-uniform quantum information masking,
Phys. Rev. A \textbf{104}, 032601 (2021).
\bibitem{li2019}
B. Li, S.-H. Jiang, X.-B. Liang, X. Li-Jost, H. Fan, and S.-M. Fei,
Deterministic versus probabilistic quantum information masking,
Phys. Rev. A \textbf{99}, 052343 (2019).
\bibitem{li2020}
M.-S. Li and K. Modi,
Probabilistic and approximate masking of quantum information,
Phys. Rev. A \textbf{102}, 022418 (2020).
\bibitem{li2025a}
X. Li, X. Shu, and H. Zhu,
Random approximate quantum information masking,
arXiv:2507.19454 (2025).
\bibitem{lie2020}
S. H. Lie and H. Jeong,
Randomness cost of masking quantum information and the information
conservation law,
Phys. Rev. A \textbf{101}, 052322 (2020).
\bibitem{ambainis2000}
A. Ambainis, M. Mosca, A. Tapp, and R. de Wolf,
Private quantum channels,
in \textit{Proceedings of the 41st Annual Symposium on
Foundations of Computer Science}
(IEEE, 2000), pp.~547--553.
\bibitem{boykin2003}
P. O. Boykin and V. Roychowdhury,
Optimal encryption of quantum bits,
Phys. Rev. A \textbf{67}, 042317 (2003).
\bibitem{hillery1999}
M. Hillery, V. Bu\v{z}ek, and A. Berthiaume,
Quantum secret sharing,
Phys. Rev. A \textbf{59}, 1829 (1999).
\bibitem{cleve1999}
R. Cleve, D. Gottesman, and H.-K. Lo,
How to share a quantum secret,
Phys. Rev. Lett. \textbf{83}, 648 (1999).
\bibitem{gottesman2000}
D. Gottesman,
Theory of quantum secret sharing,
Phys. Rev. A \textbf{61}, 042311 (2000).
\bibitem{helwig2012}
W. Helwig, W. Cui, A. Riera, J. I. Latorre, and H.-K. Lo,
Absolute maximal entanglement and quantum secret sharing,
Phys. Rev. A \textbf{86}, 052335 (2012).
\bibitem{bai2025}
C.-M. Bai, Y.-X. Shu, and S. Zhang,
Authenticable quantum secret sharing based on special entangled state,
Sci. Rep. \textbf{15}, 10819 (2025).
\bibitem{yan2026}
H. Yan \textit{et al.},
Quantum secret sharing in a triangular superconducting quantum network,
npj Quantum Inf. \textbf{12}, 194 (2026).
\bibitem{liu2021}
Z.-H. Liu \textit{et al.},
Photonic implementation of quantum information masking,
Phys. Rev. Lett. \textbf{126}, 170505 (2021).
\bibitem{zhang2021}
R.-Q. Zhang, Z. Hou, Z. Li, H. Zhu, G.-Y. Xiang, C.-F. Li,
and G.-C. Guo,
Experimental masking of real quantum states,
Phys. Rev. Applied \textbf{16}, 024052 (2021).
\bibitem{liu2025}
Z.-F. Liu \textit{et al.},
Experimental demonstration of complete quantum information masking
and generalization of quantum secret sharing,
Commun. Phys. \textbf{8}, 30 (2025).
\bibitem{li2025b}
J.-Z. Li, M.-H. Wang, and B. Zhou,
Variational quantum algorithm for designing quantum information maskers,
Commun. Theor. Phys. \textbf{77}, 035102 (2025).
\bibitem{li2026}
J. Li, D. Wang, Z. Meng, X.-X. Chen, X.-S. Shi, and A.-N. Zhang,
Controllable quantum information masking based on a single photon,
Phys. Rev. A \textbf{113}, 012611 (2026).
\bibitem{chen2026}
X.-X. Chen, J. Li, Z. Meng, Q.-Y. Wu, and A.-N. Zhang,
Automated experimental masking of qubit states on arbitrary disks
via machine learning,
Phys. Rev. A \textbf{114}, 032423 (2026).
\bibitem{honeycutt2026}
A. Honeycutt, H. Murray, and E. Chitambar,
Quantum channel masking,
Phys. Rev. A \textbf{113}, 042457 (2026).
\bibitem{sacchi2005}
M. F. Sacchi,
Optimal discrimination of quantum operations,
Phys. Rev. A \textbf{71}, 062340 (2005).
\bibitem{piani2009}
M. Piani and J. Watrous,
All entangled states are useful for channel discrimination,
Phys. Rev. Lett. \textbf{102}, 250501 (2009).
\bibitem{aharonov1998}
D. Aharonov, A. Kitaev, and N. Nisan,
Quantum circuits with mixed states,
in \textit{Proceedings of the 30th Annual ACM Symposium
on Theory of Computing}
(ACM, 1998), pp.~20--30.
\bibitem{sugiura2024}
S. Sugiura, A. Dutt, W. J. Munro, S. Zeytino\u{g}lu,
and I. L. Chuang,
Power of sequential protocols in hidden quantum channel discrimination,
Phys. Rev. Lett. \textbf{132}, 240805 (2024).
\bibitem{berta2025}
M. Berta, H.-C. Cheng, and L. Gao,
Quantum broadcast channel simulation via multipartite convex splitting,
Commun. Math. Phys. \textbf{406}, 36 (2025).
\bibitem{fang2025}
K. Fang, H. Fawzi, and O. Fawzi,
Adversarial quantum channel discrimination,
Phys. Rev. Lett. \textbf{135}, 260201 (2025).
\bibitem{kretschmann2008a}
D. Kretschmann, D. W. Kribs, and R. W. Spekkens,
Complementarity of private and correctable subsystems in quantum
cryptography and error correction,
Phys. Rev. A \textbf{78}, 032330 (2008).
\bibitem{kretschmann2008b}
D. Kretschmann, D. Schlingemann, and R. F. Werner,
The information-disturbance tradeoff and the continuity of
Stinespring's representation,
IEEE Trans. Inf. Theory \textbf{54}, 1708 (2008).
\bibitem{rsw2002}
M. B. Ruskai, S. Szarek, and E. Werner,
An analysis of completely-positive trace-preserving maps on $M_2$,
Linear Algebra Appl. \textbf{347}, 159 (2002).
\bibitem{niu1999}
C.-S. Niu and R. B. Griffiths,
Two-qubit copying machine for economical quantum eavesdropping,
Phys. Rev. A \textbf{60}, 2764 (1999).
\bibitem{Watrous2018}
J. Watrous, The Theory of Quantum Information
(Cambridge University Press, Cambridge, 2018).
\end{thebibliography}
\end{document}